\documentclass[11pt]{article}
\usepackage[a4paper,margin=1in]{geometry}
\usepackage[T1]{fontenc}
\usepackage[utf8]{inputenc}
\usepackage{lmodern,microtype}
\usepackage{amsmath,amssymb,amsthm,mathtools,bm,mathrsfs}
\usepackage{booktabs,array,enumitem,tabularx}
\usepackage{natbib}
\usepackage[colorlinks=true,linkcolor=blue,citecolor=blue,urlcolor=blue]{hyperref}
\usepackage[nameinlink,capitalise,noabbrev]{cleveref}

\newtheorem{theorem}{Theorem}[section]
\newtheorem{proposition}[theorem]{Proposition}
\newtheorem{lemma}[theorem]{Lemma}
\newtheorem{corollary}[theorem]{Corollary}

\newcommand{\cA}{\mathcal A}
\newcommand{\cR}{\mathcal R}
\newcommand{\cQ}{\mathcal Q}
\newcommand{\cM}{\mathcal M}
\newcommand{\dd}{\,\mathrm d}

\title{\textbf{Constructal Finance}\\[3pt]
\large Intermediary Constraints, Intermediation Capacity, and Endogenous Market Structure}
\author{Pascal Stiefenhofer\\
Newcastle University Business School\\
Newcastle University, Newcastle upon Tyne, United Kingdom\\
\href{mailto:pascal.stiefenhofer@newcastle.ac.uk}{\texttt{pascal.stiefenhofer@newcastle.ac.uk}}}
\date{September 19, 2026}

\begin{document}
\maketitle

\begin{abstract}
Persistent intermediary constraints can reshape who intermediates trades and how scarce capacity is allocated. This paper develops Constructal Finance as a theory of structural adaptation under finite intermediation resources. A reallocation theorem identifies the friction-adjusted direction that most rapidly lowers minimum execution cost. A projected capacity dynamic makes execution cost a Lyapunov function. A structural-selection theorem shows when cost-driven market-structure changes improve or worsen execution conditions and generate hysteresis. A U.S. Treasury specialization links tighter dealer capacity to spreads, alternative capacity, and entry. The theory separates access-improving reconfiguration from structures selected by intermediary profits and institutional costs.
\end{abstract}



\section*{Introduction}

Persistent intermediation constraints create a structural question that fixed-market-structure models do not address. A tighter dealer, funding, or balance-sheet constraint can reduce positions and turnover and raise the price of immediacy while the organization of trading is held fixed. If the constraint persists, however, the market has additional margins of adjustment. Capacity can be reallocated, alternative intermediaries can enter, order routing can change, and the set of active routes can itself change. The question in this paper is how persistent intermediation scarcity changes market structure and how to evaluate the execution consequences of that change without presupposing which market organization must emerge.

The U.S. Treasury market makes the distinction concrete. \citet{BrauningStein2026} show that tighter primary-dealer constraints reduce positions and turnover, increase intermediation compensation, amplify the yield response to net demand, lower auction bid-to-cover ratios, and raise the highest accepted auction yield. Their evidence identifies the consequences of scarce dealer capacity within a given trading structure. It does not determine how persistent scarcity changes the allocation of capacity outside the incumbent dealer route or when alternative intermediation becomes economically viable. Those slower structural responses are the object of this paper.

Existing finance provides the ingredients for this question but not a common ordering of the possible structural responses. Market-microstructure theory explains transaction costs through inventory risk, private information, order processing, and strategic order submission \citep{GlostenMilgrom1985,Kyle1985,Parlour1998}. \citet{GrossmanMiller1988} make intermediation capacity central by modelling liquidity as the equilibrium between demand for immediacy and its supply by market makers, while search-based theories of over-the-counter markets show how access to counterparties and dealers shapes spreads, delays, and prices \citep{DuffieGarleanuPedersen2005,Weill2007}. Limits-to-arbitrage and intermediary-asset-pricing models show how funding, capital, and risk-bearing constraints transmit into positions, liquidity, prices, and risk premia \citep{ShleiferVishny1997,GrombVayanos2002,BrunnermeierPedersen2009,HeKrishnamurthy2013,BrunnermeierSannikov2014,HeKellyManela2017}. Balance-sheet costs also appear in persistent pricing deviations and in transactions that consume intermediary capacity \citep{DuTepperVerdelhan2018,FleckensteinLongstaff2020}. These theories establish why intermediation capacity matters, but they generally hold the relevant market structure fixed at the horizon on which the constraint operates.

A complementary literature makes market structure endogenous. Market organization affects prices and liquidity across dealer, auction, centralized, and fragmented arrangements \citep{Kamara1988,Biais1993}. Market makers can enter when the value of supplying immediacy changes \citep{GrossmanMiller1988,Hau1998}, investors can choose among trading mechanisms \citep{ReissWerner2005}, venue competition and routing rules can redistribute liquidity \citep{GomberEtAl2017,Ye2019}, and brokerage or dealer networks can alter the counterparties through which transactions are completed \citep{HanKimNanda2024,EisfeldtEtAl2023}. Regulation can shift activity from balance-sheet-intensive market making toward alternative forms of intermediation \citep{SaarSunYangZhu2023}. Treasury clearing reforms are relevant for the same reason because central clearing can change netting, balance-sheet use, access, and the distribution of intermediation activity \citep{Patel2026,Perli2026,SECTreasuryClearing2026}. These models explain particular structural responses to particular mechanisms. They do not provide a common criterion of the form developed here for comparing feasible structural adjustments according to the execution conditions they provide for the same trading demand under finite intermediation capacity.

This paper develops Constructal Finance to provide that criterion while separating the economic mechanism that selects a market structure from the criterion used to evaluate the resulting change. At the trading horizon, the set of intermediaries and trading routes is fixed. Trading demand is allocated across those routes subject to finite intermediation capacity, which determines minimum execution cost and the marginal value of additional capacity. At the longer market-structure horizon, scarce capital, funding, collateral, or operating resources can be reallocated across routes, and entry or exit can change the set of active intermediaries. Candidate market structures are compared only after intermediation capacity has been optimally allocated within each one under the same aggregate resource constraint. The comparison therefore remains tied to the underlying economics of trade execution rather than to an unrelated reduced-form ranking.

The Financial Constructal Hypothesis adds a directional restriction on realized changes in market structure. Holding the same trading demand and contemporaneous market conditions fixed, a feasible endogenous adjustment induced by persistent capacity scarcity should not increase the minimum cost of executing that demand. Equivalently, at the same execution-cost bound, the new structure should not reduce the amount of the same trading pattern that can be completed. This is neither an optimality condition nor a definition of feasible market structure. Operating costs, adjustment costs, and intermediary profits can favor a change that worsens execution conditions, so the hypothesis is refutable within the model.

The analysis delivers five main results. First, the trade-execution problem generates shadow values for scarce intermediation capacity. A Constructal reallocation theorem then identifies the friction-adjusted direction and magnitude of access-improving structural change under a fixed aggregate intermediation resource. Capacity moves locally toward routes with greater normalized scarcity value, while a positive-definite reallocation metric allows balance-sheet, funding, collateral, and operating capacity to differ in adjustment difficulty. The associated Constructal gap gives the largest first-order execution-cost reduction attainable per unit of resource-preserving reallocation. Second, the corresponding projected capacity dynamic provides a continuous-time financial realization of Constructal adjustment within a fixed route set. It has a unique viable trajectory under standard regularity conditions, conserves the aggregate resource, makes minimum execution cost a Lyapunov function, characterizes Constructal stationarity, and rules out nonconstant periodic capacity cycles. Third, a general structural-selection theorem shows that the difference in capacity-optimized marginal execution costs determines how the execution-cost advantage of one market structure evolves with trading demand. This delivers distinct endogenous switching and liquidity thresholds, identifies open regions in which cost-based selection worsens execution conditions, and gives comparative statics for the width of the hysteresis region. Fourth, a distributed-versus-pooled specialization provides closed-form thresholds and shows how market breadth, fixed operating costs, and aggregate intermediation resources shift structural selection. Fifth, the Treasury specialization reproduces the stylized fixed-structure dealer problem in \citet{BrauningStein2026}, derives how tighter position capacity raises both the dealer scarcity value and the observable price of immediacy, and shows how that compensation signal can induce entry and post-entry expansion of alternative intermediation capacity.

The Constructal element enters when financial structure is allowed to adjust. The original Constructal Law concerns finite flow systems that possess freedom to change configuration in ways that facilitate access to the flows through them \citep{Bejan1997,BejanLorente2010}. Earlier work has explored links between Constructal reasoning, finite constraints, and economic organization \citep{BejanBadescuDeVos2000}. \citet{Rehwinkel2016} applies the Constructal Law to corporate financial risk and capital structure by studying liabilities-to-assets patterns. That application is descriptive rather than a theory of intermediation dynamics. Recent work gives the Constructal Law a dynamical formulation under irreversible constraints and discontinuous adjustment \citep{StiefenhoferDeniz2026}. The financial translation used here has four explicit ingredients. Executed trading volume is the flow, balance-sheet, funding, collateral, technological, or operating capacity supplies the finite resource, feasible capacity reallocation and changes in active routes provide freedom to reconfigure, and minimum execution cost measures resistance to the required trading flow. The Constructal reallocation theorem and the projected capacity dynamics use all four ingredients directly. They derive the direction of financial reconfiguration from marginal access values rather than attaching the Constructal label after an independently specified optimization. Total intermediation cost minimization, decentralized profit maximization, the execution-based Constructal criterion, and social welfare remain distinct throughout.

The contribution is not a claim that one particular market structure must emerge in all settings. It is a common framework linking constrained intermediation to endogenous changes in intermediation capacity and market structure, together with a precise way to compare the execution consequences of those changes. Relative to fixed-structure intermediary models, capacity allocation and the set of active intermediation routes become endogenous on a slower horizon. Relative to models of venue choice, dealer entry, network formation, and regulatory substitution, alternative structural outcomes can be compared using the same execution-cost criterion after the relevant economic mechanism has determined which outcomes are feasible. Relative to \citet{BrauningStein2026}, the paper preserves the fixed-structure dealer mechanism and adds a decentralized path from persistent dealer scarcity to alternative intermediation capacity and entry.

The paper proceeds as follows. Section 1 defines the trade-execution problem, intermediation capacity, cost-bounded trading capacity, and the Financial Constructal Hypothesis. Section 2 derives the Constructal reallocation theorem, continuous-time capacity adjustment, market-structure selection, switching thresholds, and hysteresis. Section 3 develops the Treasury specialization. Section 4 discusses interpretation and scope. Section 5 concludes.

\section{Model}

The model separates a trading horizon from a market-structure horizon. At the trading horizon, the available intermediaries and trading routes, together with their capacities, are fixed. At the market-structure horizon, intermediation capacity can be reallocated and routes can enter or exit. The same minimum-execution-cost value function underlies both horizons.

Let $V$ be a finite set of potential market participants or trading interfaces that can be active over the market-structure horizon. A particular market structure activates a directed set of intermediation routes $E\subseteq V\times V$. An edge $e\in E$ is a trading or intermediation route. Potential intermediaries that are inactive in a structure have no active incident routes. A market structure is
\begin{equation}
A=(E,K),
\label{eq:marketstructure}
\end{equation}
where $K=(K_e)_{e\in E}$ and $K_e\geq0$ is the intermediation capacity available on route $e$. The analysis concerns one economically comparable class of transactions over a fixed measurement interval.

Let
\begin{equation}
b=(b_v)_{v\in V},
\qquad
\sum_{v\in V}b_v=0,
\label{eq:netrequirement}
\end{equation}
be the net trading requirement. Positive $b_v$ denotes net acquisition and negative $b_v$ net disposal. Required gross trading quantity is
\begin{equation}
Q(b)=\frac12\sum_{v\in V}|b_v|.
\label{eq:grosstransactions}
\end{equation}
Zero aggregate net demand is therefore compatible with positive gross trading because transactions redistribute claims across market participants.

Let $f_e\geq0$ denote executed trading volume routed through $e$. Let $\bar B_E$ be the node--edge incidence matrix of the directed intermediation network. The full conservation system $\bar B_Ef=b$ contains one redundant equation in each connected component. Let $B_E$ denote a full-row-rank reduction obtained by deleting one such equation per component and let $b_E$ be the corresponding reduced trading-requirement vector. Whenever the original node requirements balance within each connected component, $B_Ef=b_E$ is equivalent to the full conservation system. All optimization and KKT arguments below use this reduced representation, so accounting redundancy does not enter the constraint qualification. Route $e$ uses intermediation capacity according to a continuously differentiable requirement function $d_e(f_e;X)$ satisfying
\begin{equation}
d_e(0;X)=0,
\qquad
d_e'(f_e;X)>0,
\qquad
d_e(f_e;X)\longrightarrow\infty
\quad\text{as }f_e\longrightarrow\infty.
\label{eq:capacityrequirement}
\end{equation}
The units of $K_e$ are the economically relevant capacity units for the route. They can be units of position capacity, collateral, processing capacity, or another specified intermediation resource. A feasible allocation of trading volume satisfies
\begin{equation}
B_Ef=b_E,
\qquad
f_e\geq0,
\qquad
d_e(f_e;X)\leq K_e
\quad(e\in E).
\label{eq:flowfeasibility}
\end{equation}

The contemporaneous market state $X$ collects the variables held fixed when two market structures are compared, including prices, inventories, volatility, and order imbalance when they enter execution costs. For each route, let
\begin{equation}
p_e(u,K_e;X)\geq0
\label{eq:marginalexecutioncost}
\end{equation}
be marginal execution cost when trading volume routed through $e$ is $u$. It is measured in currency per unit of the transaction claim, or in basis points after normalization by price. The function can represent a marginal effective spread, marginal implementation shortfall, or marginal price concession. We assume $p_e$ is continuous, weakly increasing in $u$, and weakly decreasing in $K_e$ on the relevant domain.

For a feasible flow $f$, aggregate execution cost is
\begin{equation}
\mathscr D(E,K;X,f)
=
\sum_{e\in E}\int_0^{f_e}p_e(u,K_e;X)\,\dd u.
\label{eq:aggregateexecutioncost}
\end{equation}
The integral uses $p_e$ as a marginal cost schedule. An observed average spread is therefore not identified with $p_e$ without an explicit mapping between the two.

For fixed market structure $A=(E,K)$, the trading-horizon value function is
\begin{equation}
\cR(E,K;X,b)
=
\min_f
\left\{
\mathscr D(E,K;X,f)
\ \middle|\ 
B_Ef=b_E,\ f\geq0,\ d_e(f_e;X)\leq K_e\ \forall e
\right\}.
\label{eq:effectiveR}
\end{equation}
We write $\cR(A;X,b)$ interchangeably with $\cR(E,K;X,b)$ and set $\cR(A;X,b)=+\infty$ when the feasible-flow set is empty. Whenever the feasible-flow set is nonempty, continuity and the capacity restrictions ensure existence. Strict convexity of $\mathscr D$ on the feasible set gives uniqueness. Lemma~\ref{lem:flowexistence} records these statements formally.

The Constructal correspondence is exact at this point. The flow is the executed trading vector $f$ required to implement $b$. The financial architecture, or more conventionally the market structure, is $A=(E,K)$ and therefore includes both the active intermediation routes and the distribution of capacity across them. The global resistance to the required transaction flow is $\cR(A;X,b)$, the least execution cost attainable within that structure. Freedom to morph consists of feasible changes in $K$ and, on the slower structural margin, feasible changes in $E$. A fall in $\cR$ therefore means that the reconfigured financial system accommodates the same required trades at lower execution resistance. The quantity-side measure $\cQ$ below gives the corresponding access ordering at a common execution-cost bound.

Intermediation capacity uses scarce financial or technological resources. For a fixed route set $E$, let $w_e>0$ be the amount of a common intermediation resource required per unit of capacity on route $e$. Feasible capacity vectors satisfy
\begin{equation}
\sum_{e\in E}w_eK_e\leq\bar C,
\qquad
\bar C<\infty.
\label{eq:capacityresource}
\end{equation}
The common resource can represent equity capital, funding, collateral, technology expenditure, or another input used to create intermediation capacity. The weights $w_e$ convert heterogeneous route-specific capacity units into units of that common resource.

To express liquidity in quantity terms, fix a reference trading pattern $\hat b$ with $Q(\hat b)=1$ and an aggregate execution-cost bound $\bar P$. Define the cost-bounded trading capacity of market structure $A$ by
\begin{equation}
\cQ(A;X,\hat b,\bar P)
=
\sup\left\{
q\geq0
\ \middle|\ 
\cR(A;X,q\hat b)\leq\bar P
\right\}.
\label{eq:access}
\end{equation}
Thus $\cQ$ is the largest scale of the reference trading demand that the market structure can execute without exceeding the stated cost bound. It is a deliberately narrow liquidity measure. It does not represent participation rights or legal market access.

\begin{lemma}[Pointwise duality between execution cost and cost-bounded trading capacity]
\label{thm:duality}
Suppose $q\mapsto\cR(A;X,q\hat b)$ and $q\mapsto\cR(A';X,q\hat b)$ are finite, continuous, and strictly increasing on a common interval. Fix an interior $q$ such that $\bar P_q$ defined below lies in the interior of the ranges of both maps on that interval, and set
\begin{equation}
\bar P_q=\cR(A;X,q\hat b).
\label{eq:matchedbound}
\end{equation}
Then
\begin{equation}
\cR(A';X,q\hat b)\leq\cR(A;X,q\hat b)
\label{eq:Rorder}
\end{equation}
if and only if
\begin{equation}
\cQ(A';X,\hat b,\bar P_q)
\geq
\cQ(A;X,\hat b,\bar P_q)=q.
\label{eq:Qorder}
\end{equation}
Strict inequality on one side is equivalent to strict inequality on the other. If \eqref{eq:Rorder} holds for every interior $q$ in the common interval, the corresponding cost-bounded trading-capacity ordering holds at every matched cost bound.
\end{lemma}

\begin{proof}
Write $R_A(q)=\cR(A;X,q\hat b)$ and $R_{A'}(q)=\cR(A';X,q\hat b)$. Continuity and strict monotonicity give strictly increasing inverses on their ranges. Since $\bar P_q=R_A(q)$,
\[
\cQ(A;X,\hat b,\bar P_q)=R_A^{-1}(\bar P_q)=q.
\]
If $R_{A'}(q)\leq\bar P_q$, then by the definition of the inverse,
\[
R_{A'}^{-1}(\bar P_q)\geq q,
\]
which is \eqref{eq:Qorder}. Conversely, if $R_{A'}^{-1}(\bar P_q)\geq q$, monotonicity of $R_{A'}$ gives
\[
R_{A'}(q)\leq
R_{A'}\!\left(R_{A'}^{-1}(\bar P_q)\right)
=\bar P_q
=R_A(q).
\]
The same argument with strict inequalities proves the strict version.
\end{proof}

Let $\cA$ be the set of market structures satisfying the relevant technological, regulatory, and resource restrictions, including \eqref{eq:capacityresource}. For each $A\in\cA$, let
\begin{equation}
\cM(A)\subseteq\cA
\label{eq:reachableset}
\end{equation}
be the market structures that can be reached from $A$ through one feasible adjustment allowed by the financial environment. Such an adjustment can alter intermediation capacity, add or remove a route, change routing possibilities, or change the market mechanism through which trades are intermediated. The correspondence $\cM$ is determined by technology, regulation, contracting, and market organization rather than by the Constructal restriction.

The financial form of the Constructal Law is built from four model primitives already defined above. The flow is executed trading volume, the finite constraints are intermediation capacities and the aggregate resource $\bar C$, freedom to change configuration is represented by feasible variation in $K$ and by the reachability correspondence $\cM$, and access is evaluated by $\cR$ or, equivalently at a matched bound, by $\cQ$. The Financial Constructal Hypothesis is the directional restriction on realized endogenous changes generated from these primitives. Consider a transition $A_\tau\to A_{\tau+1}\in\cM(A_\tau)$ induced by persistent scarcity of intermediation capacity. Holding the same trading requirement $b$ and contemporaneous market state $X$ fixed, the hypothesis predicts
\begin{equation}
\cR(A_{\tau+1};X,b)
\leq
\cR(A_\tau;X,b).
\label{eq:FCH}
\end{equation}
By Lemma~\ref{thm:duality}, this is equivalent to weakly greater cost-bounded trading capacity at the matched execution-cost bound. Equation~\eqref{eq:FCH} is not a definition of structural change. A feasible endogenous transition that raises $\cR$ contradicts the hypothesis even when the transition reduces total intermediation cost or is otherwise feasible.

Three objects are therefore kept separate. The trading problem \eqref{eq:effectiveR} determines execution cost for a fixed market structure. Economic incentives determine which feasible structural changes agents choose. The Financial Constructal Hypothesis asks whether the resulting change improves execution conditions for the same trading demand.

\section{Constructal Finance Results}\label{sec:results}

All results are generated from the minimum-execution-cost value function in \eqref{eq:effectiveR}. The first theorem derives the marginal value of intermediation capacity and establishes differentiability of the global value function. The next two theorems are the core Constructal Finance results. The first converts capacity shadow values into the unique steepest resource-preserving direction of lower minimum execution cost and identifies a measurable reallocation gap. The second turns that local direction into a feasible projected capacity dynamic for which minimum execution cost is a Lyapunov function. A parallel-route corollary then gives signed demand comparative statics. Capacity is subsequently optimized within alternative market structures, and a general threshold theorem determines when market-structure selection leads or lags an improvement in execution conditions and how adjustment costs generate hysteresis. Closed-form distributed-versus-pooled results follow as a specialization.

\begin{theorem}[Capacity shadow values and endogenous capacity allocation]
\label{thm:capacityshadow}
Fix a route set $E$, trading requirement $b$, and state $X$. Suppose $p_e$ and $d_e$ are twice continuously differentiable and the trading problem \eqref{eq:effectiveR} has a unique solution $f^*(K)$. Let $\mathcal I$ denote the active inequality constraints at that solution. Assume the gradients of the conservation constraints and the constraints in $\mathcal I$ satisfy the linear-independence constraint qualification, every active inequality satisfies strict complementarity, and the strong second-order sufficient condition holds on the tangent space of the active constraints. Then there is a neighborhood of $K$ on which the differentiable KKT branch is the unique global optimizer of the trading problem. Consequently the global value function $\cR(E,K;X,b)$ is continuously differentiable on that neighborhood and
\begin{equation}
\frac{\partial\cR}{\partial K_e}
=
\int_0^{f_e^*}
\frac{\partial p_e(u,K_e;X)}{\partial K_e}\,\dd u
-\xi_e^*,
\label{eq:envelopeK}
\end{equation}
where $\xi_e^*\geq0$ is the multiplier on $d_e(f_e;X)\leq K_e$.

Define the marginal value of route capacity by
\begin{equation}
\nu_e(K;X,b)
\equiv
-\frac{\partial\cR}{\partial K_e}
=
\xi_e^*
-
\int_0^{f_e^*}p_{eK}(u,K_e;X)\,\dd u.
\label{eq:capacityshadowvalue}
\end{equation}
If $p_{eK}\leq0$, then $\nu_e\geq0$. If capacity affects execution cost only through the feasibility constraint, then $\nu_e=\xi_e^*$.

At the market-structure horizon, hold the active route set fixed and solve
\begin{equation}
\min_{K_e>0\ (e\in E)}\ \cR(E,K;X,b)
\qquad
\text{subject to}
\qquad
\sum_{e\in E}w_eK_e\leq\bar C.
\label{eq:uppercapacityproblem}
\end{equation}
At an interior regular optimum $K^*$ there is a multiplier $\Lambda\geq0$ such that
\begin{equation}
\nu_e(K^*;X,b)=\Lambda w_e
\qquad(e\in E),
\label{eq:capacityequalization}
\end{equation}
with
\begin{equation}
\Lambda\left(\bar C-\sum_{e\in E}w_eK_e^*\right)=0.
\label{eq:resourcecomplementarity}
\end{equation}
If $\nu_e(K^*;X,b)>0$ for at least one active route, then $\Lambda>0$ and the resource constraint binds. If $\cR$ is convex on the feasible capacity set, these conditions are sufficient for a global optimum. Strict convexity gives a unique capacity allocation.
\end{theorem}

\noindent\emph{Proof.} See Appendix~\ref{app:proofs}.

Theorem~\ref{thm:capacityshadow} links trading demand to capacity investment. The trading problem identifies where intermediation capacity is scarce and the marginal execution-cost benefit of relaxing each constraint. The theorem by itself is a parametric finance result. The distinct Constructal content begins when the system is given freedom to reallocate a fixed finite resource across routes and the direction of that reallocation is evaluated by its effect on global execution resistance.

For a fixed active route set, write the common-resource allocation as
\begin{equation}
x_e\equiv w_eK_e,
\qquad
\sum_{e\in E}x_e=\bar C,
\label{eq:resourcecoordinates}
\end{equation}
and define the normalized marginal access value
\begin{equation}
\rho_e(x;X,b)
\equiv
\frac{\nu_e(K;X,b)}{w_e}
=-\frac{\partial\cR}{\partial x_e}.
\label{eq:normalizedaccessvalue}
\end{equation}
Thus $\rho_e$ is the reduction in minimum execution cost generated by one additional unit of the common intermediation resource placed on route $e$. A resource-preserving reconfiguration direction $g$ in the $x$ coordinates satisfies $\mathbf 1^{\top}g=0$ and remains feasible for sufficiently small moves from an interior allocation.

Different financial resources need not be equally easy to relocate. Let $H=H^{\top}\succ0$ be a positive-definite reallocation-friction metric in the common-resource coordinates. Its diagonal terms can represent route-specific adjustment difficulty and its off-diagonal terms can represent coupled reallocation costs. The scale of $H$ fixes the unit in which reallocation intensity is measured. Define
\begin{equation}
\bar\rho_H(x)
\equiv
\frac{\mathbf 1^{\top}H^{-1}\rho(x)}
{\mathbf 1^{\top}H^{-1}\mathbf 1}
\label{eq:metricmean}
\end{equation}
and the friction-adjusted Constructal gap
\begin{equation}
\mathfrak G_H(x)
\equiv
\left[
\bigl(\rho-\bar\rho_H\mathbf 1\bigr)^{\top}
H^{-1}
\bigl(\rho-\bar\rho_H\mathbf 1\bigr)
\right]^{1/2}.
\label{eq:constructalgap}
\end{equation}

\begin{theorem}[Friction-adjusted Constructal reallocation under finite intermediation resources]
\label{thm:constructalreallocation}
Fix $E$, $X$, and $b$, and let $x$ be an interior regular allocation with $\mathbf 1^{\top}x=\bar C$. Suppose $\cR$ is differentiable at $x$. For every resource-preserving direction $g$,
\begin{equation}
D_x\cR[g]
=-\rho^{\top}g.
\label{eq:constructaldirectional}
\end{equation}
For two active routes $i$ and $j$, the infinitesimal transfer direction that moves the common resource from $j$ toward $i$ lowers minimum execution cost if and only if
\begin{equation}
\rho_i>\rho_j.
\label{eq:pairwiseconstructal}
\end{equation}
Consequently every sufficiently small feasible transfer in that direction is access improving.

Among all resource-preserving directions with unit friction-adjusted intensity,
\begin{equation}
\mathbf 1^{\top}g=0,
\qquad
g^{\top}Hg\leq1,
\label{eq:metricdirectionset}
\end{equation}
the largest attainable first-order reduction in minimum execution cost is exactly $\mathfrak G_H(x)$. If $\mathfrak G_H(x)>0$, the unique maximizing direction is
\begin{equation}
g_H^{C}(x)
=
\frac{H^{-1}\bigl(\rho(x)-\bar\rho_H(x)\mathbf 1\bigr)}
{\mathfrak G_H(x)}.
\label{eq:constructaldirection}
\end{equation}
and
\begin{equation}
- D_x\cR[g_H^{C}]
=\mathfrak G_H(x).
\label{eq:constructalgain}
\end{equation}
The condition $\mathfrak G_H(x)=0$ is independent of $H$ and holds if and only if
\begin{equation}
\frac{\nu_e}{w_e}=\Lambda
\qquad(e\in E)
\label{eq:constructalstationarity}
\end{equation}
for a common scalar $\Lambda$. Thus the metric changes the path and speed of feasible reallocation but not the interior Constructal stationarity condition. If $\cR$ is convex in $x$ on the resource simplex, \eqref{eq:constructalstationarity} is sufficient for global minimization of execution cost, and strict convexity makes that allocation unique. Every direction with $D_x\cR[g]<0$ satisfies the Financial Constructal Hypothesis locally and, under Lemma~\ref{thm:duality}, strictly increases cost-bounded trading capacity at the matched execution-cost bound for a sufficiently small move.
\end{theorem}

\noindent\emph{Proof.} See Appendix~\ref{app:proofs}.

When $H=I$, \eqref{eq:metricmean} becomes the cross-route mean of $\rho$ and
\begin{equation}
\mathfrak G_I(x)
=\left\|P\rho(x)\right\|_2,
\qquad
P=I-\frac{1}{m}\mathbf 1\mathbf 1^{\top},
\quad m=|E|.
\label{eq:euclideangap}
\end{equation}
The Euclidean formula is therefore a special case rather than a maintained assumption about financial adjustment technology.

Theorem~\ref{thm:constructalreallocation} is the local law of financial reconfiguration. It uses the four Constructal ingredients directly. Trading flow is fixed, the aggregate intermediation resource is finite, the allocation has freedom to change while conserving that resource, and the preferred direction is the feasible direction that most rapidly lowers global execution resistance after accounting for financial reallocation frictions. The scalar $\mathfrak G_H$ is zero only when normalized marginal capacity values are equalized across active routes, so it measures the remaining first-order opportunity for access-improving reconfiguration.

The local law also induces a continuous-time adjustment rule. Let $\mathcal X$ be a nonempty compact convex set of feasible common-resource allocations contained in
\[
\left\{x\geq0:\mathbf 1^{\top}x=\bar C\right\}
\]
on which the fixed trading requirement remains feasible and $\cR(x)$ is continuously differentiable. For $x\in\mathcal X$, let $T_{\mathcal X}(x)$ be its tangent cone. Define the friction-adjusted projected velocity as the unique solution
\begin{equation}
v_H(x)
\equiv
\arg\max_{v\in T_{\mathcal X}(x)}
\left\{
\rho(x)^{\top}v-\frac12 v^{\top}Hv
\right\}.
\label{eq:metricprojectedvelocity}
\end{equation}
This is the $H$-metric projection of $H^{-1}\rho(x)$ onto the feasible tangent cone. Projected dynamical systems and their variational-inequality characterization are established mathematical tools \citep{DupuisNagurney1993,NagurneyZhang1996}. The finance-specific object here is the vector field generated by intermediation scarcity values and the reallocation metric $H$.

\begin{theorem}[Constructal capacity dynamics and metric-invariant stationarity]
\label{thm:constructaldynamics}
Suppose $\rho=-\nabla_x\cR$ is locally Lipschitz on a neighborhood of $\mathcal X$ and $H=H^{\top}\succ0$ is fixed. Define the Constructal capacity dynamic by
\begin{equation}
\dot x=v_H(x).
\label{eq:constructaldynamics}
\end{equation}
From every $x_0\in\mathcal X$, the projected system has a unique absolutely continuous solution that remains in $\mathcal X$ and preserves $\mathbf 1^{\top}x=\bar C$. Along that solution, for almost every $t$,
\begin{equation}
\frac{\dd}{\dd t}\cR(x(t))
=-\dot x(t)^{\top}H\dot x(t)
\leq0.
\label{eq:constructallyapunov}
\end{equation}
The inequality is strict whenever capacity is moving. Thus minimum execution cost is a Lyapunov function, every nonstationary trajectory satisfies the differential form of the Financial Constructal Hypothesis, and no nonconstant periodic capacity orbit is possible within a fixed route set.

At an interior point of the resource simplex,
\begin{equation}
\dot x
=H^{-1}\bigl(\rho-\bar\rho_H\mathbf 1\bigr),
\qquad
\frac{\dd}{\dd t}\cR(x(t))
=-\mathfrak G_H(x(t))^2.
\label{eq:interiormetricdynamic}
\end{equation}
A feasible allocation $x^*$ is stationary if and only if
\begin{equation}
\rho(x^*)^{\top}(y-x^*)\leq0
\qquad\text{for every }y\in\mathcal X.
\label{eq:constructalVI}
\end{equation}
The stationary set is therefore independent of the positive-definite metric $H$. If $\cR$ is convex on $\mathcal X$, \eqref{eq:constructalVI} is equivalent to global minimization of execution cost on $\mathcal X$. If $\cR$ is strictly convex, the Constructally stationary allocation is unique.
\end{theorem}

\noindent\emph{Proof.} See Appendix~\ref{app:proofs}.

Theorems~\ref{thm:constructalreallocation} and \ref{thm:constructaldynamics} provide the continuous part of Constructal Finance. The first identifies the direction and magnitude of access-improving reconfiguration from marginal capacity values while allowing financially meaningful adjustment frictions. The second shows that repeatedly following the feasible friction-adjusted direction generates monotone reduction in global execution resistance while preserving the finite aggregate resource. The stationary allocation does not depend on the chosen positive-definite reallocation metric, although the adjustment path does. Discrete entry, exit, and changes in the active route set are treated below and need not coincide with this within-structure Constructal direction.

A transparent specialization gives signed comparative statics. Suppose the relevant transaction routes are fixed and route $e$ must carry persistent trading volume $q_e>0$. Let $\psi_e(q_e,K_e)$ be the minimum execution cost attributable to that route. Assume $\psi_e$ is twice continuously differentiable and
\begin{equation}
\psi_{eK}<0,
\qquad
\psi_{eKK}>0,
\qquad
\psi_{eqK}<0.
\label{eq:reducedcostconditions}
\end{equation}
The reduced capacity problem is
\begin{equation}
\min_{K_1,\ldots,K_m>0}
\sum_{e=1}^m\psi_e(q_e,K_e)
\qquad
\text{subject to}
\qquad
\sum_{e=1}^m w_eK_e\leq\bar C.
\label{eq:generalcapacityproblem}
\end{equation}
It is the parallel-route specialization of \eqref{eq:uppercapacityproblem}, with $\nu_e=-\psi_{eK}$.

\begin{corollary}[Persistent trading demand reallocates scarce capacity]
\label{thm:capacitycomparative}
Suppose $m\geq2$ and the solution to \eqref{eq:generalcapacityproblem} is interior. Then the resource constraint binds, the solution is unique, and
\begin{equation}
-\frac{\psi_{eK}(q_e,K_e^*)}{w_e}=\Lambda
\qquad(e=1,\ldots,m).
\label{eq:marginalrelief}
\end{equation}
If $q_i$ increases while the other trading requirements remain fixed, then
\begin{equation}
\frac{\partial K_i^*}{\partial q_i}>0,
\qquad
\frac{\partial K_j^*}{\partial q_i}<0
\quad(j\neq i).
\label{eq:capacityreallocation}
\end{equation}
\end{corollary}

\noindent\emph{Proof.} See Appendix~\ref{app:proofs}.

For the homogeneous specialization
\begin{equation}
\psi_e(q_e,K_e)=a_eq_e^{\gamma}K_e^{-\eta},
\qquad
a_e,\gamma,\eta>0,
\label{eq:homogeneous}
\end{equation}
condition \eqref{eq:marginalrelief} gives
\begin{equation}
K_e^*
=\bar C
\frac{a_e^{1/(\eta+1)}w_e^{-1/(\eta+1)}q_e^{\gamma/(\eta+1)}}
{\sum_jw_j^{\eta/(\eta+1)}a_j^{1/(\eta+1)}q_j^{\gamma/(\eta+1)}}.
\label{eq:capacityscale}
\end{equation}
The expression shows how persistent trading demand changes relative capacity shares when aggregate intermediation resources are fixed.

To compare market structures without breaking the connection to the capacity problem, define the capacity-optimized value of route set $E$ by
\begin{equation}
\mathcal V_E(X,b)
=
\inf_{K_e>0}
\left\{
\cR(E,K;X,b)
\ \middle|\ 
\sum_{e\in E}w_eK_e\leq\bar C
\right\}.
\label{eq:topologyvalue}
\end{equation}
The infimum is taken over capacity allocations within a fixed market structure. When it is attained, $\mathcal V_E$ is that structure's minimum execution cost after optimal capacity allocation. The specializations below satisfy attainment. Market-structure selection compares these values after accounting separately for operating and adjustment costs.

\begin{theorem}[Marginal execution costs, structural selection, and hysteresis]
\label{thm:selectionliquidity}
Let trading demand vary as $b(q)=q\hat b$ on an open interval $I$. Consider two feasible market structures, indexed by $s\in\{0,1\}$, and let
\[
\mathcal V_s(q)
\]
denote their capacity-optimized minimum execution costs under the same aggregate intermediation resource $\bar C$. Suppose that for each $s$ the nested trade-execution and capacity problems have unique regular optimizers on $I$ and that $\mathcal V_s$ is continuously differentiable there. Define the capacity-optimized marginal execution cost
\begin{equation}
M_s(q)\equiv \frac{\dd\mathcal V_s(q)}{\dd q}
\label{eq:marginaloptimizedexecution}
\end{equation}
and suppose
\begin{equation}
M_0(q)>M_1(q)
\qquad\text{for all }q\in I.
\label{eq:marginaladvantage}
\end{equation}
Let
\begin{equation}
\Delta(q)\equiv \mathcal V_0(q)-\mathcal V_1(q),
\qquad
\Delta_G\equiv G_1-G_0,
\label{eq:generalseparation}
\end{equation}
where $G_s$ is the operating cost of structure $s$ over one structural decision interval. Let $\chi_{01},\chi_{10}>0$ be the adjustment expenditures for switching from $0$ to $1$ and from $1$ to $0$. Assume the three levels
\[
0,
\qquad
\Delta_G-\chi_{10},
\qquad
\Delta_G+\chi_{01}
\]
belong to the range $\Delta(I)$.

Then $\Delta$ is strictly increasing and there are unique thresholds $q_A,q_{10},q_{01}\in I$ satisfying
\begin{align}
\Delta(q_A)&=0,
\label{eq:generalaccessboundary}\\
\Delta(q_{10})&=\Delta_G-\chi_{10},
\label{eq:generalreverseboundary}\\
\Delta(q_{01})&=\Delta_G+\chi_{01}.
\label{eq:generalforwardboundary}
\end{align}
Moreover,
\begin{equation}
q_{10}<q_{01}.
\label{eq:generalhysteresisordering}
\end{equation}
If exact indifference preserves the inherited structure, a market currently in structure $0$ switches to $1$ only when $q>q_{01}$, whereas a market currently in structure $1$ switches to $0$ only when $q<q_{10}$. Hence $[q_{10},q_{01}]$ is a region of structural history dependence.

The Financial Constructal Hypothesis is satisfied by the forward switch $0\to1$ at its endogenous boundary if and only if
\begin{equation}
\Delta_G+\chi_{01}\geq0,
\label{eq:generalforwardconstructal}
\end{equation}
and by the reverse switch $1\to0$ at its endogenous boundary if and only if
\begin{equation}
\Delta_G-\chi_{10}\leq0.
\label{eq:generalreverseconstructal}
\end{equation}
Thus economic selection and improved execution conditions are not equivalent. If $\Delta_G+\chi_{01}<0$, then $q_{01}<q_A$ and every forward switch selected for
\begin{equation}
q\in(q_{01},q_A)
\label{eq:forwarddivergenceregion}
\end{equation}
raises minimum execution cost. If $\Delta_G-\chi_{10}>0$, then $q_{10}>q_A$ and a reverse switch at any
\begin{equation}
q\in(q_A,q_{10})
\label{eq:reversedivergenceregion}
\end{equation}
raises minimum execution cost.

Finally, the switching thresholds satisfy
\begin{align}
\frac{\partial q_{01}}{\partial\chi_{01}}
&=\frac{1}{M_0(q_{01})-M_1(q_{01})}>0,
\label{eq:forwardcostcomparative}\\
\frac{\partial q_{10}}{\partial\chi_{10}}
&=-\frac{1}{M_0(q_{10})-M_1(q_{10})}<0,
\label{eq:reversecostcomparative}\\
\frac{\partial q_{01}}{\partial\Delta_G}
&=\frac{1}{M_0(q_{01})-M_1(q_{01})}>0,
\qquad
\frac{\partial q_{10}}{\partial\Delta_G}
=\frac{1}{M_0(q_{10})-M_1(q_{10})}>0.
\label{eq:operatingcostcomparative}
\end{align}
The hysteresis width therefore increases strictly with either adjustment cost. Its sensitivity is governed by the inverse difference in capacity-optimized marginal execution costs at the corresponding boundary.
\end{theorem}

\noindent\emph{Proof.} See Appendix~\ref{app:proofs}.

The economic content of Theorem~\ref{thm:selectionliquidity} comes from the single-crossing condition \eqref{eq:marginaladvantage}, stated in terms of capacity-optimized marginal execution costs. It determines how the execution-cost advantage of one market structure changes with trading demand. Operating and adjustment costs then shift the endogenous switching boundaries away from the liquidity boundary $q_A$. The theorem therefore identifies conditions under which market-structure selection must lag an improvement in execution conditions, conditions under which it can precede that improvement, and the exact sensitivity of the resulting hysteresis region to switching frictions.

Consider $n\geq2$ identical trading requirements of size $q$. In the distributed market structure $E_D$, each requirement is intermediated through a dedicated route carrying volume $q$. In the pooled structure $E_H$, the same requirements are aggregated through one common intermediation route carrying volume $nq$. Links that are identical across the two structures are suppressed from the reduced graph because they contribute the same execution cost to both and cancel in the comparison. Set $w_e=1$ in this specialization. To make the hard-capacity domain explicit, let the capacity requirements at the relevant market state satisfy
\begin{equation}
d_D(q;X)=\varphi_D q,
\qquad
d_H(nq;X)=\varphi_H n q,
\qquad
\varphi_D,\varphi_H>0.
\label{eq:structuralhardcapacity}
\end{equation}
At the resource-optimal allocations $K_i=\bar C/n$ and $K_H=\bar C$, both structures are feasible on
\begin{equation}
0<q<\bar q,
\qquad
\bar q
\equiv
\frac{\bar C}{n\max\{\varphi_D,\varphi_H\}}.
\label{eq:commonfeasibleinterval}
\end{equation}
The threshold results below are stated for thresholds lying in this common feasible interval. Let the marginal execution-cost schedules be
\begin{align}
p_D(u,K)&=\gamma a_Du^{\gamma-1}K^{-\eta},
\label{eq:distributedmarginal}\\
p_H(u,K)&=\delta a_Hu^{\delta-1}K^{-\eta},
\label{eq:pooledmarginal}
\end{align}
with $a_D,a_H,\eta>0$ and $1\leq\delta<\gamma$.

The intermediation resource constraint binds in both market structures. Symmetry and strict convexity give $K_i^*=\bar C/n$ for every distributed route, while the pooled route receives $K_H^*=\bar C$. Hence
\begin{align}
\mathcal V_D(q)
&=\alpha q^{\gamma},
&\alpha&\equiv a_Dn^{\eta+1}\bar C^{-\eta},
\label{eq:distributedexecution}\\
\mathcal V_H(q)
&=\beta q^{\delta},
&\beta&\equiv a_Hn^{\delta}\bar C^{-\eta}.
\label{eq:hierarchicalexecution}
\end{align}
These are market-structure value functions generated by the same execution-cost and capacity primitives as Theorem~\ref{thm:capacityshadow}. On the increasing branch of their execution-cost difference, the operating-cost and switching comparisons below are a closed-form specialization of Theorem~\ref{thm:selectionliquidity}.

Let $G_D$ and $G_H$ be the monetary operating costs of the two market structures over one decision interval, with
\begin{equation}
F\equiv G_H-G_D>0.
\label{eq:fixedstructuralcosts}
\end{equation}
The total intermediation-cost criterion is
\begin{equation}
J_S(q)=G_S+\mathcal V_S(q),
\qquad
S\in\{D,H\}.
\label{eq:totalstructuralcost}
\end{equation}
Define
\begin{equation}
\Delta_J(q)
\equiv
J_D(q)-J_H(q)
=-F+\alpha q^{\gamma}-\beta q^{\delta},
\label{eq:deltaPrimitive}
\end{equation}
and
\begin{equation}
\Delta_V(q)
\equiv
\mathcal V_D(q)-\mathcal V_H(q)
=\alpha q^{\gamma}-\beta q^{\delta}.
\label{eq:deltaExecution}
\end{equation}

\begin{theorem}[Trading-volume threshold after optimal capacity allocation]
\label{thm:hierarchy}
Suppose the total-cost threshold $q^*$ characterized below satisfies $q^*<\bar q$. Then the smaller thresholds $q_m$ and $q_A$ also lie in the common feasible interval. Let
\begin{equation}
q_m
=\left(\frac{\beta\delta}{\alpha\gamma}\right)^{1/(\gamma-\delta)},
\qquad
q_A
=\left(\frac{\beta}{\alpha}\right)^{1/(\gamma-\delta)}.
\label{eq:qmqa}
\end{equation}
Then $q_m<q_A$. The total-cost difference $\Delta_J$ has a unique positive zero $q^*$ and
\begin{equation}
q_m<q_A<q^*.
\label{eq:thresholdordering}
\end{equation}
The distributed structure minimizes total intermediation cost for $q<q^*$ and the pooled structure does so for $q>q^*$. Minimum execution cost is ordered by $q_A$. The distributed structure has lower minimum execution cost for $0<q<q_A$, while the pooled structure has lower minimum execution cost for $q>q_A$. Consequently, a continuous upward transition selected at $q^*$ occurs only after pooled intermediation has become superior on the execution-cost criterion.

The structural threshold satisfies
\begin{equation}
\frac{\partial q^*}{\partial F}>0,
\qquad
\frac{\partial q^*}{\partial \alpha}<0,
\qquad
\frac{\partial q^*}{\partial \beta}>0,
\qquad
\frac{\partial q^*}{\partial\bar C}>0.
\label{eq:qstarcomparative}
\end{equation}
The last derivative holds for the primitive coefficients in \eqref{eq:distributedexecution}--\eqref{eq:hierarchicalexecution} and equals
\begin{equation}
\frac{\partial q^*}{\partial\bar C}
=
\frac{\eta F}{\bar C\,\Delta_J'(q^*)}>0.
\label{eq:qstarresource}
\end{equation}
The execution-cost threshold can also be written in primitive parameters as
\begin{equation}
q_A
=
\left(\frac{a_H}{a_D}\right)^{1/(\gamma-\delta)}
 n^{(\delta-\eta-1)/(\gamma-\delta)},
\qquad
\frac{\partial\log q_A}{\partial\log n}
=
\frac{\delta-\eta-1}{\gamma-\delta}.
\label{eq:qAmarketscale}
\end{equation}
Thus greater market breadth lowers the trading-volume threshold at which pooled intermediation has lower execution cost when $\delta<\eta+1$, leaves it unchanged when $\delta=\eta+1$, and raises it when $\delta>\eta+1$.
\end{theorem}

\noindent\emph{Proof.} See Appendix~\ref{app:proofs}.

Theorem~\ref{thm:hierarchy} embeds market-structure choice inside the same capacity-constrained framework. The execution-cost threshold $q_A$ depends on the relative execution technologies of the optimized structures. Because the common resource factor $\bar C^{-\eta}$ multiplies both structure values, $q_A$ is invariant to a proportional expansion of the shared intermediation resource in this homogeneous specialization. The total intermediation cost threshold $q^*$ is not invariant because fixed operating costs do not scale with $\bar C$. Greater aggregate structural capacity therefore raises $q^*$ by reducing the variable-cost advantage that high trading volume gives to pooled intermediation relative to the fixed operating-cost difference.

The market-structure transition analysis below is intentionally discrete. Related work on regime-switching economic dynamics and nonsmooth periodic stability shows how discontinuous changes between economic regimes can instead be represented in continuous time \citep{StiefenhoferGiesl2019Switching,StiefenhoferGiesl2019Periodic}. The present results do not require a Filippov differential inclusion. They isolate the financial threshold and execution-cost ordering mechanism before introducing a richer law of motion for market structure.

Let $\chi_{DH}>0$ be the adjustment expenditure incurred when the structure changes from distributed to pooled intermediation during a decision interval, and let $\chi_{HD}>0$ be the corresponding expenditure for the reverse change. These adjustment costs are measured in the same monetary units and over the same decision interval as $J_S(q)$. Current trading volume is treated as persistent over that interval. On the increasing branch $q>q_m$, define
\begin{equation}
\Gamma(D,q)=
\begin{cases}
D,&\Delta_J(q)\leq\chi_{DH},\\
H,&\Delta_J(q)>\chi_{DH},
\end{cases}
\qquad
\Gamma(H,q)=
\begin{cases}
D,&\Delta_J(q)<-\chi_{HD},\\
H,&\Delta_J(q)\geq-\chi_{HD}.
\end{cases}
\label{eq:transitionrule}
\end{equation}
At exact indifference the inherited market structure is retained.

\begin{corollary}[Closed-form hysteresis in distributed and pooled intermediation]
\label{thm:hysteresis}
Suppose $q_{DH}<\bar q$ and
\begin{equation}
0<\chi_{HD}<-\Delta_J(q_m),
\qquad
\chi_{DH}>0.
\label{eq:hystcostcondition}
\end{equation}
There are unique thresholds on the increasing branch satisfying
\begin{equation}
\Delta_J(q_{HD})=-\chi_{HD},
\qquad
\Delta_J(q_{DH})=\chi_{DH},
\label{eq:hysteresisthresholds}
\end{equation}
and
\begin{equation}
q_m<q_{HD}<q^*<q_{DH}.
\label{eq:hysteresisordering}
\end{equation}
For every $q\in[q_{HD},q_{DH}]$, \eqref{eq:transitionrule} retains the inherited market structure, so this interval is a region of history dependence. Its width increases with either switching cost.

For any realized switch $D\to H$ at trading volume $q$, the Financial Constructal Hypothesis is satisfied if and only if $q\geq q_A$. For any realized switch $H\to D$, it is satisfied if and only if $q\leq q_A$. If trading volume changes continuously and switches occur by crossing the endogenous boundaries, the upward switch is always Constructal-consistent because $q_{DH}>q^*>q_A$. The downward switch is Constructal-consistent if and only if
\begin{equation}
\chi_{HD}\geq F.
\label{eq:reverseconstructalcondition}
\end{equation}
\end{corollary}

\noindent\emph{Proof.} See Appendix~\ref{app:proofs}.

The sequence is now fully nested. The trading problem produces capacity shadow values. The Constructal reallocation theorem converts those values into the direction and magnitude of access-improving resource reallocation, while the projected Constructal dynamic turns that local direction into monotone within-structure evolution. Capacity-optimized execution costs then determine the structural selection thresholds. Switching costs generate history dependence around those thresholds. The Financial Constructal Hypothesis therefore operates both as a local law of capacity reconfiguration and as a separate criterion for discrete changes in market structure, and it can disagree with market-structure selection by total cost.

\section{Treasury Intermediation and Dealer Constraints}
\label{sec:application}

This section specializes the framework to U.S. Treasury intermediation. The fixed-structure benchmark is the stylized dealer problem in \citet{BrauningStein2026}. Their empirical analysis shows that tighter primary-dealer constraints reduce positions and turnover and increase intermediation compensation. The extension here does not reproduce their empirical identification or their yield and auction results. It preserves the dealer optimization problem that they use to interpret the shadow cost of capacity and then adds a slower structural margin through alternative intermediation.

Let $s\geq0$ denote the dealer's bid--ask spread, $t(s)>0$ Treasury turnover, and $\delta(s)$ the dealer's net Treasury position. Let $r$ denote the net return on the position and let $\bar\delta>0$ denote the relevant position limit. The benchmark dealer solves
\begin{equation}
\max_s\ s\,t(s)+r\,\delta(s)
\qquad
\text{subject to}
\qquad
|\delta(s)|\leq\bar\delta.
\label{eq:BSbenchmark}
\end{equation}
For a positive position and a binding constraint, let $\lambda_D\geq0$ denote the multiplier. The first-order condition is
\begin{equation}
t(s)+s t'(s)
=(\lambda_D-r)\delta'(s).
\label{eq:BSFOC}
\end{equation}
Define the intermediation margin $\mu=st/\delta$, the spread elasticity of turnover $\varepsilon_t=(s/t)t'(s)$, and the spread elasticity of the position $\varepsilon_\delta=(s/\delta)\delta'(s)$. Then
\begin{equation}
\mu(1+\varepsilon_t)
=(\lambda_D-r)\varepsilon_\delta.
\label{eq:BSelasticity}
\end{equation}
When $\varepsilon_\delta\neq0$, the dealer shadow value can therefore be written as
\begin{equation}
\lambda_D
=r+\mu\frac{1+\varepsilon_t}{\varepsilon_\delta}.
\label{eq:shadowrecovery}
\end{equation}
Equation~\eqref{eq:shadowrecovery} is the same accounting relation used by \citet{BrauningStein2026} to recover the shadow cost of dealer constraints from the spread elasticities and the intermediation margin.

\begin{proposition}[Fixed structure reproduces the stylized dealer benchmark]
\label{prop:nestingBS}
Suppose the Treasury structure contains only the incumbent dealer route and all structural variables are held fixed. Then the dealer's trading-horizon problem is exactly \eqref{eq:BSbenchmark}. If the dealer value function is differentiable in $\bar\delta$, the envelope theorem gives
\begin{equation}
\frac{\partial V_D}{\partial\bar\delta}=\lambda_D,
\label{eq:dealershadow}
\end{equation}
so $\lambda_D$ is the dealer's private marginal value of an additional unit of position capacity.

On a positive-position interval, suppose $\delta(s)$ is continuously differentiable, $\delta'(s)<0$, and locally one-to-one. Let $s=s(\delta)$ denote its local inverse and define dealer profit as a function of position by
\begin{equation}
\pi_D(\delta)
=s(\delta)t(s(\delta))+r\delta.
\label{eq:dealerprofitposition}
\end{equation}
If $\pi_D'(\delta)>0$ and $\pi_D''(\delta)<0$ on the relevant binding interval, then
\begin{equation}
\lambda_D(\bar\delta)=\pi_D'(\bar\delta),
\qquad
\frac{\dd\lambda_D}{\dd\bar\delta}=\pi_D''(\bar\delta)<0.
\label{eq:dealershadowmonotonicity}
\end{equation}
If in addition the second-order condition in the spread problem is strict,
\begin{equation}
\mathcal H_D
\equiv
2t'(s)+s t''(s)-(\lambda_D-r)\delta''(s)<0,
\label{eq:dealerSOC}
\end{equation}
then the spread is locally increasing in the dealer shadow value,
\begin{equation}
\frac{\dd s_D}{\dd\lambda_D}
=\frac{\delta'(s_D)}{\mathcal H_D}>0.
\label{eq:spreadshadow}
\end{equation}
\end{proposition}

\begin{proof}
With one dealer route and fixed structure, the choice variable, objective, and feasible set coincide with \eqref{eq:BSbenchmark}. The argmax correspondence and KKT conditions therefore coincide with the stylized problem in \citet{BrauningStein2026}. At a positive binding position, stationarity gives \eqref{eq:BSFOC}, while differentiability and the envelope theorem give \eqref{eq:dealershadow}.

Local invertibility permits the equivalent positive-position problem
\[
\max_{0\leq\delta\leq\bar\delta}\pi_D(\delta).
\]
Since $\pi_D'>0$, the upper bound binds and $\delta^*=\bar\delta$. The KKT condition gives $\pi_D'(\bar\delta)=\lambda_D$. Differentiating yields \eqref{eq:dealershadowmonotonicity}.

Finally define
\[
F_D(s,\lambda)
=t(s)+s t'(s)-(\lambda-r)\delta'(s).
\]
At the optimum, $F_D=0$ and $F_{D,s}=\mathcal H_D<0$. Since $F_{D,\lambda}=-\delta'(s)$, the implicit-function theorem gives
\[
\frac{\dd s_D}{\dd\lambda_D}
=-\frac{F_{D,\lambda}}{F_{D,s}}
=\frac{\delta'(s_D)}{\mathcal H_D}>0,
\]
proving \eqref{eq:spreadshadow}.
\end{proof}

The scalar $\theta$ indexes persistent tightness of the constraint relevant to the Treasury transaction class under study. It can represent a risk-insensitive balance-sheet constraint or a risk-sensitive limit. In the latter case, the mapping from $\theta$ into effective position capacity can differ across maturity or risk classes. The theorem below is therefore interpreted class by class when constraint exposure is heterogeneous. Let
\begin{equation}
K_D(\theta)=\bar\delta(\theta)=\bar K_D(\theta),
\qquad
\bar K_D'(\theta)<0.
\label{eq:dealerCap}
\end{equation}
Define the dealer scarcity value
\begin{equation}
z_D(\theta)
=\lambda_D\!\left(\bar K_D(\theta)\right).
\label{eq:dealerscarcitystate}
\end{equation}
By \eqref{eq:dealershadowmonotonicity},
\begin{equation}
z_D'(\theta)
=\pi_D''\!\left(\bar K_D(\theta)\right)\bar K_D'(\theta)>0.
\label{eq:dealerscarcityderivative}
\end{equation}
The economically observable compensation signal is the incumbent spread
\begin{equation}
m_D(\theta)
\equiv
s_D\!\left(z_D(\theta)\right).
\label{eq:dealercompensation}
\end{equation}
Equations~\eqref{eq:spreadshadow} and \eqref{eq:dealerscarcityderivative} imply
\begin{equation}
m_D'(\theta)
=
\frac{\dd s_D}{\dd\lambda_D}\,z_D'(\theta)>0.
\label{eq:dealercompensationresponse}
\end{equation}
Thus the structural mechanism does not require an alternative intermediary to observe another dealer's multiplier. Tightening raises the incumbent scarcity value, the dealer first-order condition translates that scarcity into a higher observable price of immediacy, and the alternative intermediary responds to that compensation opportunity.

To measure the amount of Treasury turnover supportable by a structure, specialize the general capacity requirement to the maintained spread ceiling $\bar s$. The two spread objects have different roles. The endogenous $m_D=s_D$ is the observed compensation outcome of the dealer problem, whereas $\bar s$ is a fixed counterfactual ceiling used only to compare transaction capacity across structures. For channel $m$, let
\begin{equation}
d_m^T(x_m;\bar s,X)\leq K_m
\label{eq:treasurycapacityrequirement}
\end{equation}
mean that turnover $x_m$ can be intermediated without exceeding the channel's position or balance-sheet capacity at the maintained market state. Assume $d_m^T$ is continuous and strictly increasing in $x_m$. The stand-alone supportable turnover of channel $m$ is
\begin{equation}
\tau_m(K_m,\bar s,X)
=
\sup\left\{x_m\geq0:\ d_m^T(x_m;\bar s,X)\leq K_m\right\}.
\label{eq:channelturnovercapacity}
\end{equation}
For a market structure $A$ with active routes $m=1,\ldots,M(A)$, let $H_A(x;X)\leq0$ collect any shared clearing, settlement, funding, collateral, or other system constraints that couple their turnover capacities. Aggregate supportable turnover is
\begin{equation}
\mathcal T(A,\bar s;X)
=
\max_{x\geq0}
\left\{
\sum_{m=1}^{M(A)}x_m
\ \middle|\ 
 d_m^T(x_m;\bar s,X)\leq K_m(A)\ \forall m,
\ H_A(x;X)\leq0
\right\}.
\label{eq:turnoverAccess}
\end{equation}
This definition avoids equating net position capacity mechanically with gross turnover. If routes are independent so that $H_A$ is absent, then $\mathcal T=\sum_m\tau_m$. The linear case
\begin{equation}
d_m^T(x_m;\bar s,X)=\kappa_m x_m,
\qquad \kappa_m>0,
\label{eq:linearturnoverrequirement}
\end{equation}
is a special case with
\begin{equation}
\tau_m(K_m,\bar s,X)=\frac{K_m}{\kappa_m}.
\label{eq:dealerturnovercapacity}
\end{equation}
The formal Financial Constructal comparison continues to use minimum execution cost in \eqref{eq:FCH}; $\mathcal T$ is a Treasury-specific capacity counterpart.

Let $N$ be a feasible alternative intermediation route. Entry adds this route at the same value of $\theta$. If active, the alternative chooses capacity $K_N>0$. Let $R_N(K_N,m_D)$ be gross revenue from supplying alternative intermediation when the observable compensation signal is $m_D$, let $c_N(K_N)$ be variable capacity cost, and let $F_N>0$ be the fixed activation cost. Revenue, variable cost, and the activation cost are measured over the same structural decision interval. Normalize $R_N(0,m)=c_N(0)=0$. The alternative intermediary solves
\begin{equation}
\max_{K_N\geq0}
\left\{
R_N(K_N,m_D)-c_N(K_N)-F_N\mathbf 1_{\{K_N>0\}}
\right\}.
\label{eq:alternativeProfit}
\end{equation}
For the active-capacity problem assume
\begin{equation}
R_{NKK}\leq0,
\qquad
c_N''>0,
\qquad
R_{NKm}>0,
\qquad
R_{Nm}>0.
\label{eq:opportunityComplementarity}
\end{equation}
The increasing-differences condition $R_{NKm}>0$ states that a higher observed compensation for immediacy raises the marginal revenue from alternative capacity. A finance-native sufficient specification is
\begin{equation}
R_N(K,m)=m\,h(K),
\qquad
h(0)=0,
\quad h'(K)>0,
\quad h''(K)\leq0,
\label{eq:alternativerevenueexample}
\end{equation}
where $h(K)$ is the turnover service flow that can be supplied with alternative capacity $K$ over the measurement interval. This gives $R_{NKm}=h'(K)>0$ and $R_{Nm}=h(K)>0$ for $K>0$.

Define variable operating surplus by
\begin{equation}
W_N(m)
=
\max_{K_N\geq0}
\left\{
R_N(K_N,m)-c_N(K_N)
\right\}.
\label{eq:operatingsurplus}
\end{equation}
Assume the active problem has an interior maximizer $\widehat K_N(m)>0$ on the relevant interval.

\begin{theorem}[Scarcity-induced entry, capacity expansion, and turnover recovery]
\label{thm:treasuryrecovery}
Under \eqref{eq:opportunityComplementarity}, the active-capacity choice is unique and satisfies
\begin{equation}
R_{NK}(\widehat K_N(m),m)
=c_N'(\widehat K_N(m)).
\label{eq:alternativeFOC}
\end{equation}
Its response to the observable compensation signal is
\begin{equation}
\frac{\dd\widehat K_N}{\dd m}
=
\frac{R_{NKm}}
{c_N''-R_{NKK}}
>0,
\label{eq:alternativecapacityresponse}
\end{equation}
and therefore
\begin{equation}
\frac{\dd\widehat K_N}{\dd\theta}
=
\frac{R_{NKm}\,m_D'(\theta)}
{c_N''-R_{NKK}}
>0.
\label{eq:alternativecapacitytheta}
\end{equation}
Moreover,
\begin{equation}
W_N'(m)
=R_{Nm}(\widehat K_N(m),m)>0.
\label{eq:surplusenvelope}
\end{equation}
If there are $\theta_L<\theta_H$ such that
\begin{equation}
W_N(m_D(\theta_L))<F_N<W_N(m_D(\theta_H)),
\label{eq:entrycrossing}
\end{equation}
then there is a unique compensation threshold $m_E$ satisfying
\begin{equation}
W_N(m_E)=F_N
\label{eq:entrythreshold}
\end{equation}
and a unique corresponding constraint threshold $\theta_E\in(\theta_L,\theta_H)$ with $m_D(\theta_E)=m_E$. The alternative route is inactive for $\theta<\theta_E$ and active with capacity $\widehat K_N(m_D(\theta))$ for $\theta>\theta_E$.

For the closed-form recovery condition, suppose that after entry the two routes are independent with respect to the turnover-capacity problem, so $H_A$ is absent, and that $\tau_D$ and $\tau_N$ are continuously differentiable in capacity with $\tau_{mK}>0$. Then
\begin{equation}
T^*(\theta)
=
\tau_D(\bar K_D(\theta),\bar s,X)
+
\tau_N(\widehat K_N(m_D(\theta)),\bar s,X),
\label{eq:treasuryturnovercapacity}
\end{equation}
and
\begin{equation}
\frac{\dd T^*}{\dd\theta}
=
\tau_{D,K}\bar K_D'(\theta)
+
\tau_{N,K}
\frac{R_{NKm}\,m_D'(\theta)}{c_N''-R_{NKK}}.
\label{eq:turnoverrecoveryderivative}
\end{equation}
Alternative capacity fully offsets the marginal loss of incumbent supportable turnover if and only if
\begin{equation}
\tau_{N,K}
\frac{R_{NKm}\,m_D'(\theta)}{c_N''-R_{NKK}}
\geq
-\tau_{D,K}\bar K_D'(\theta).
\label{eq:marginalrecoverycondition}
\end{equation}
Under the linear specialization \eqref{eq:linearturnoverrequirement}, $\tau_{m,K}=1/\kappa_m$, so \eqref{eq:marginalrecoverycondition} reduces to the familiar capacity-per-turnover formula.

Finally, suppose entry preserves every incumbent route and incumbent capacity at the same $\theta$ and does not tighten any shared system constraint in $H_A$. Then the post-entry feasible trading-flow set contains the pre-entry set. Minimum execution cost therefore cannot increase, which is a sufficient condition for the Financial Constructal inequality in this entry specialization. If entry consumes a shared resource, changes incumbent capacity, or tightens a coupled system constraint, feasible-set inclusion need not hold and the comparison must be evaluated directly through \eqref{eq:FCH}.
\end{theorem}

\noindent\emph{Proof.} See Appendix~\ref{app:proofs}.

The theorem closes the Treasury mechanism without treating a private multiplier as an observable market signal. Constraint tightening lowers available incumbent position capacity, raises its private shadow value, and raises the spread under the dealer first-order and second-order conditions. The higher observable compensation for immediacy raises the marginal return to alternative capacity. If operating surplus then covers the fixed activation cost, a new route enters. After entry, the turnover effect depends on the capacity technology of both routes and on any shared system constraint rather than on an assumed one-for-one conversion between position capacity and gross turnover.

For a finite tightening from $\theta_0$ to $\theta_1>\theta_0$ after entry, the independent-channel recovery condition is
\begin{align}
&\tau_N\!\left(\widehat K_N(m_D(\theta_1)),\bar s,X\right)
-
\tau_N\!\left(\widehat K_N(m_D(\theta_0)),\bar s,X\right)
\notag\\
&\qquad\geq
\tau_D\!\left(\bar K_D(\theta_0),\bar s,X\right)
-
\tau_D\!\left(\bar K_D(\theta_1),\bar s,X\right).
\label{eq:finiteRecovery}
\end{align}
This condition reduces to the linear $K/\kappa$ comparison only under \eqref{eq:linearturnoverrequirement}.

Table~\ref{tab:BScomparison} separates the fixed-structure benchmark from the structural implications derived here.

\begin{table}[!htbp]
\centering
\caption{Fixed-structure benchmark and structural extension}
\label{tab:BScomparison}
\scriptsize
\setlength{\tabcolsep}{3pt}
\renewcommand{\arraystretch}{1.02}
\begin{tabularx}{\textwidth}{@{}>{\raggedright\arraybackslash}p{0.19\textwidth}
>{\raggedright\arraybackslash}X
>{\raggedright\arraybackslash}X
>{\raggedright\arraybackslash}X@{}}
\toprule
\textbf{Object} & \textbf{Fixed-structure benchmark} & \textbf{Structural extension} & \textbf{Additional implication} \\
\midrule
Dealer constraint & A tighter relevant constraint lowers available position capacity. & The same trading-horizon response occurs before structural adjustment. & The scalar $\theta$ is interpreted for the relevant constraint and Treasury class. \\
Capacity scarcity & $\lambda_D$ is the private marginal value of relaxing dealer position capacity. & Concavity makes $\lambda_D$ rise as the binding limit tightens. & Equation~\eqref{eq:shadowrecovery} links the shadow value to the margin and spread elasticities. \\
Observable compensation & The spread adjusts with the dealer constraint. & Under \eqref{eq:dealerSOC}, scarcity raises the incumbent spread $m_D=s_D$. & Alternative intermediaries react to observable compensation rather than to another dealer's multiplier. \\
Treasury turnover & Tighter constraints reduce incumbent turnover. & Supportable turnover is defined by $d_m^T$ and may also face shared constraints $H_A$. & The linear formula $K_m/\kappa_m$ is a special case rather than a maintained identity. \\
Market structure & The trading mechanism is fixed. & A fixed activation cost generates $m_E$ and $\theta_E$. & Crossing the threshold changes the set of active intermediation routes. \\
Alternative capacity & No structural capacity response is available. & Active capacity satisfies \eqref{eq:alternativeFOC} and rises with $m_D$ under $R_{NKm}>0$. & The chain is scarcity to spread to alternative capacity. \\
Cost-bounded trading capacity & The benchmark concerns the incumbent dealer route. & Nested entry weakly lowers minimum execution cost only when incumbent opportunities and shared constraints are preserved. & Otherwise the Financial Constructal comparison must be computed directly. \\
Recovery after tightening & Incumbent supportable turnover falls. & Alternative capacity responds through \eqref{eq:alternativecapacitytheta}. & Full marginal recovery is characterized by \eqref{eq:marginalrecoverycondition}. \\
\bottomrule
\end{tabularx}
\begin{minipage}{0.98\textwidth}
\footnotesize
\textit{Notes.} The fixed-structure column reproduces the economic objects in the stylized dealer problem of \citet{BrauningStein2026}. The structural columns report results derived here after observable intermediation compensation is allowed to affect entry and capacity outside the incumbent route.
\end{minipage}
\end{table}

The application therefore has a precise boundary. It reproduces the dealer optimization problem used by \citet{BrauningStein2026} to interpret positions, turnover, spreads, and the shadow cost of constraints. It does not claim to reproduce their empirical identification, heterogeneous SLR and VaR treatment effects, yield amplification, or auction outcomes. Those objects require additional empirical or asset-pricing structure. The contribution here is narrower and structural. It shows how persistent scarcity in the incumbent dealer route can transmit through an observable price of immediacy into entry and capacity outside that route.

\section{Discussion}\label{sec:discussion}

The common value function connects Constructal Finance to established financial intermediation theory while adding a distinct structural law. Market makers supply immediacy by absorbing order imbalance and inventory risk \citep{GrossmanMiller1988,GlostenMilgrom1985,Kyle1985}, and limits-to-arbitrage and intermediary-asset-pricing models show how balance-sheet and funding constraints transmit into positions, liquidity, prices, and risk premia \citep{ShleiferVishny1997,GrombVayanos2002,BrunnermeierPedersen2009,HeKrishnamurthy2013,BrunnermeierSannikov2014}. The lower-level problem in \eqref{eq:effectiveR} preserves that fixed-structure logic. Theorem~\ref{thm:capacityshadow} converts constrained execution into marginal values of capacity. Theorem~\ref{thm:constructalreallocation} then does the specifically Constructal work. Under a finite aggregate intermediation resource, it derives the friction-adjusted direction in which capacity should move to obtain the greatest local reduction in execution resistance and shows that the size of this opportunity is measured by $\mathfrak G_H$. Theorem~\ref{thm:constructaldynamics} turns the same marginal values into a feasible dynamic for which execution cost is a Lyapunov function. The metric $H$ changes the adjustment path but not the stationary allocation. Constructal Finance therefore does not merely rename a static capacity optimum. It identifies a direction of structural motion, a metric-invariant stationarity condition, and a monotone access-improving dynamic from financial primitives.

This formal contribution also differs from earlier direct uses of the Constructal Law in finance. \citet{Rehwinkel2016} studies whether corporate liabilities-to-assets patterns are consistent with Constructal reasoning. The present theory instead derives intermediation reallocation, continuous capacity adjustment, and discrete market-structure comparisons from transaction-flow and capacity primitives. The claim is therefore not that Constructal reasoning has never appeared in finance, but that the financial structural law developed here is a different theoretical object.

The second literature makes market structure endogenous. Market makers enter when the value of supplying immediacy changes \citep{GrossmanMiller1988,Hau1998}, traders choose among mechanisms with different execution properties \citep{Biais1993,ReissWerner2005}, fragmentation and routing rules redistribute liquidity across venues \citep{GomberEtAl2017,Ye2019}, and brokerage or dealer networks change the counterparties through which transactions can be completed \citep{HanKimNanda2024,EisfeldtEtAl2023}. Regulation can also shift activity from balance-sheet-intensive market making toward alternative forms of intermediation \citep{SaarSunYangZhu2023}. Constructal Finance does not replace these mechanism-specific theories. It provides a common way to compare the execution consequences of alternative market structures after the economic mechanism has determined which structures are feasible. Theorem~\ref{thm:selectionliquidity} formalizes the distinction. A structural transition can reduce total intermediation cost and still raise minimum execution cost when operating-cost advantages are sufficiently large, while nonnegative operating and adjustment-cost disadvantages make total-cost selection imply the Constructal ordering.

The market-structure results sharpen this distinction because intermediation capacity is optimized within each candidate structure before the structures are compared. The distributed and pooled value functions in \eqref{eq:distributedexecution}--\eqref{eq:hierarchicalexecution} are therefore not independent reduced forms. They are nested values of the same execution-cost problem under the same aggregate intermediation resource. The execution-cost threshold $q_A$ and the total-cost threshold $q^*$ answer different questions. The first identifies where pooled intermediation lowers minimum execution cost. The second identifies where that execution advantage is large enough to cover the additional fixed operating cost. The ordering $q_A<q^*$ shows formally why better execution conditions and market-structure selection by total cost are related but distinct.

Switching costs make the distinction sharper. The hysteresis region permits the same current trading volume to support different inherited structures. A continuous upward switch lowers minimum execution cost because it occurs above $q_A$. A continuous downward switch does so only when the exit boundary lies at or below $q_A$. If trading volume jumps, Constructal consistency is determined by the realized trading volume at the switching date rather than by the location of the threshold that would have been crossed under continuous adjustment. The Financial Constructal Hypothesis therefore places a restriction on realized structural direction that is neither a definition nor a mechanical implication of total intermediation cost minimization.

The Treasury specialization connects the same logic to dealer constraints. \citet{BrauningStein2026} identify the trading-horizon consequences of tighter primary-dealer constraints. Related work links Treasury liquidity to dealer inventories and balance-sheet capacity \citep{Fleming2003,DuffieEtAl2023} and connects issuance and auction order flow to limited dealer risk-bearing capacity \citep{FlemingLiuNguyen2026}. Proposition~\ref{prop:nestingBS} reproduces the stylized dealer benchmark and uses its multiplier $\lambda_D$ as the private marginal value of dealer capacity. It then derives how a higher shadow value raises the observable spread. Theorem~\ref{thm:treasuryrecovery} makes the structural link explicit. Alternative capacity responds through $R_{NKm}$ to the observable compensation signal $m_D=s_D$, and the chain rule in \eqref{eq:alternativecapacitytheta} maps a tighter incumbent constraint into a decentralized capacity response outside the incumbent route.

This mechanism is relevant to changes in Treasury market infrastructure without implying a preferred market organization. Central clearing can alter netting, balance-sheet use, access, and the distribution of intermediation activity \citep{Patel2026,Perli2026,SECTreasuryClearing2026}. Nonbank entry, dealer consolidation, venue fragmentation, and clearing can each change route sets, capacity requirements, and execution-cost schedules. The theory therefore does not identify centralization, fragmentation, entry, or consolidation with better liquidity. The relevant comparison holds trading demand and contemporaneous market conditions fixed and evaluates minimum execution cost. The nested-entry result in the Treasury theorem is only a sufficient special case because the new route preserves the incumbent feasible set.

The model also identifies precise failure conditions. Structural adjustment can be absent because the feasible adjustment set contains no alternative. Capacity resources can remain slack when their marginal execution value is zero. Alternative entry can fail because operating surplus never covers $F_N$. Post-entry capacity expansion can fail because $R_{NKm}\leq0$, because dealer scarcity does not raise observable intermediation compensation, or because shared system constraints prevent new capacity from translating into additional supportable turnover. Full turnover recovery can fail because the alternative response is too weak relative to the loss of incumbent capacity. A total-cost-reducing market-structure switch can violate the Financial Constructal Hypothesis when it raises minimum execution cost for the same trading demand. These are restrictions on the economics of the model rather than qualifications added after the fact.

The common-state comparison in \eqref{eq:FCH} is deliberate. A structural transition can itself change prices, inventories, volatility, and order imbalance, so an unconditional before-and-after comparison would combine the effect of market structure with changes in contemporaneous market conditions. Holding $X$ and trading demand fixed isolates the structural margin. Extensions can endogenize the feedback from structure into $X$, but the directional restriction then has to be evaluated on a counterfactual common-state basis if it is to retain a distinct structural interpretation.

A remaining limitation concerns the dynamics of topology rather than the dynamics of capacity. Theorem~\ref{thm:constructaldynamics} gives a continuous-time law for resource-preserving capacity reallocation while the active route set is fixed. Entry, exit, and changes in trading topology are still represented through discrete feasible alternatives and switching rules. The model therefore does not yet characterize continuous-time interaction between smooth capacity adjustment and nonsmooth topology change, including sliding along an institutional boundary or recurrent switching across market structures. Nonsmooth economic dynamics based on omega-limit sets and time-periodic Filippov systems provide tools for studying such regime behavior and switching boundaries \citep{Stiefenhofer2020Omega,Stiefenhofer2025TimePeriodic}. Contraction and spectral methods for planar Filippov systems provide complementary conditions for existence, uniqueness, and exponential stability of nonsmooth periodic orbits \citep{Stiefenhofer2025CAMS,Stiefenhofer2025PLA}. A natural extension is therefore a hybrid Constructal Finance system in which the within-topology projected dynamic \eqref{eq:constructaldynamics} is coupled to endogenous switching manifolds generated by financial constraints. That extension would determine when structural adjustment converges, switches finitely many times, slides on a boundary, or supports recurrent regime behavior.

The execution criterion is narrower than social welfare. The model ranks structures by minimum execution cost for the same trading demand, or equivalently by cost-bounded trading capacity at the matched execution-cost bound. Welfare additionally depends on investor surplus, intermediary profits, asset prices, concentration, counterparty exposure, operational dependence, systemic risk, and other externalities. The intermediary-asset-pricing literature shows why balance-sheet capacity can affect equilibrium prices and risk premia \citep{HeKrishnamurthy2013,BrunnermeierSannikov2014,HeKellyManela2017}, while the market-structure literature shows that the allocation of liquidity across institutions can have distributional and strategic consequences \citep{Biais1993,SaarSunYangZhu2023}. A welfare analysis therefore requires an explicit social objective containing those objects. The Financial Constructal Hypothesis supplies an execution-based liquidity ordering rather than a welfare theorem.

The unified mechanism can be summarized as
\[
\begin{aligned}
\text{trading demand}
&\longrightarrow \text{capacity-constrained execution}\\
&\longrightarrow \text{marginal value of intermediation capacity}\\
&\longrightarrow \text{capacity allocation within market structure}\\
&\longrightarrow \text{market-structure change or intermediary entry}\\
&\longrightarrow \text{execution-cost comparison}.
\end{aligned}
\]
The first two arrows are generated by constrained financial optimization. The Constructal reallocation theorem and projected capacity dynamic govern how scarcity gradients translate into access-improving capacity movement, while discrete market-structure selection can either follow or violate that direction. The final comparison records whether the realized structural change satisfies the Financial Constructal Hypothesis.

\section{Conclusion}

This paper develops Constructal Finance from four financial primitives. Trading demand generates a flow through an intermediation system, intermediation capacity is finite, scarce resources can be reallocated across routes, and financial access is evaluated by the minimum cost of executing the same required trades. The first foundational theorem shows that a sufficiently small resource-preserving transfer lowers execution resistance exactly when it moves resources toward the route with the larger normalized marginal capacity value. More generally, a positive-definite reallocation metric yields the unique friction-adjusted steepest direction of Constructal improvement, and $\mathfrak G_H$ measures the remaining first-order gain per unit of reallocation intensity. The second foundational theorem turns this direction into a projected capacity dynamic that has a unique viable trajectory under standard regularity conditions, conserves the aggregate resource, and makes minimum execution cost a Lyapunov function. Constructal stationarity is metric invariant and is characterized by the absence of any feasible access-improving capacity motion rather than being imposed as a label on a static optimum.

Allowing the set of intermediation routes to change creates a second structural margin. Capacity-optimized marginal execution costs determine how the relative execution advantage of competing market structures changes with trading demand. Operating and adjustment costs shift the endogenous switching boundaries away from the Constructal access boundary and generate hysteresis. The general theorem identifies open regions in which a cost-selected change in market structure worsens execution conditions and derives how the switching boundaries respond to adjustment costs. The distributed-versus-pooled example then delivers closed-form versions of these thresholds. The Financial Constructal Hypothesis therefore has independent content at both margins. It determines the local direction of resource-preserving capacity adaptation and provides a refutable criterion for discrete changes in market structure that are selected by operating costs or private incentives.

The Treasury specialization carries this mechanism into a decentralized dealer setting. The stylized fixed-structure problem in \citet{BrauningStein2026} provides the private marginal value of incumbent position capacity. Persistent tightening raises that scarcity value and, under the dealer second-order condition, raises the observable price of immediacy. Higher intermediation compensation increases the return to alternative capacity and can induce entry. The model derives the resulting entry threshold, the post-entry capacity response, and the condition under which alternative intermediation offsets the loss of incumbent supportable turnover.

The economic mechanism can therefore be summarized as
\[
\begin{aligned}
\text{trading demand}
&\longrightarrow \text{scarce intermediary capacity}
\longrightarrow \text{capacity investment}\\
&\longrightarrow \text{market-structure change}
\longrightarrow \text{execution-cost comparison}.
\end{aligned}
\]
Scarcity values and financial constraints generate the local incentives to move capacity. The Constructal reallocation theorem identifies the access-improving direction of that movement, while the projected dynamic shows how such movement monotonically lowers execution resistance. Discrete entry and market-structure change remain economically selected and can therefore agree with or violate the Constructal direction. This separation makes Constructal Finance a refutable theory of financial structural adaptation rather than a restatement of cost minimization.

\appendix
\section{Proofs and supporting mathematical result}
\label{app:proofs}

\paragraph{Proof of Theorem~\ref{thm:capacityshadow}}
\begin{proof}
For fixed $K$, write the Lagrangian of \eqref{eq:effectiveR} as
\[
\mathcal L_f
=
\mathscr D(E,K;X,f)
+\zeta^{\top}(B_Ef-b_E)
+\sum_{e\in E}\xi_e\bigl(d_e(f_e;X)-K_e\bigr)
-\sum_{e\in E}\omega_e f_e.
\]
Consider the KKT equations restricted to the active inequalities at the reference solution. Let $A_*$ be the Jacobian with respect to $f$ of the conservation equations and those active inequalities, and let
\[
H_*=\nabla_{ff}^2\mathcal L_f(f^*,\zeta^*,\xi^*,\omega^*)
\]
be the Lagrangian Hessian. The Jacobian of the active KKT equations with respect to the primal variables and active multipliers has the bordered form
\[
\mathcal K_*
=
\begin{pmatrix}
H_*&A_*^{\top}\\
A_*&0
\end{pmatrix}.
\]
Suppose $\mathcal K_*(z,y)^{\top}=0$. Then $A_*z=0$ and
\[
z^{\top}H_*z
=-z^{\top}A_*^{\top}y
=0.
\]
The strong second-order sufficient condition implies $z=0$ for every nonzero feasible tangent direction, so $z=0$. The remaining equation $A_*^{\top}y=0$ and linear independence of the active constraint gradients imply $y=0$. Hence $\mathcal K_*$ is nonsingular. The implicit-function theorem gives a unique local differentiable solution of the active KKT equations with respect to $K$. Strict complementarity and continuity of the resulting multipliers preserve the active and inactive inequality status in a sufficiently small neighborhood. The same regularity conditions give local strong regularity of the nonlinear program, so this KKT branch is the only stationary solution in a neighborhood of $f^*$.

It remains to connect that local branch to the global value function $\cR$. Let $K^n\to K$ and suppose, contrary to the claim, that there are global minimizers $\widetilde f^n$ different from the regular branch $f^*(K^n)$ for arbitrarily large $n$. Because $K^n$ stays in a compact neighborhood of $K$ and each $d_e(\cdot;X)$ is increasing and unbounded, all feasible flows for these nearby problems lie in one common compact box. Passing to a subsequence gives $\widetilde f^n\to\bar f$. Continuity of the constraints implies that $\bar f$ is feasible at $K$. Global optimality gives
\[
\mathscr D(E,K^n;X,\widetilde f^n)
\leq
\mathscr D(E,K^n;X,f^*(K^n)).
\]
The differentiable KKT branch satisfies $f^*(K^n)\to f^*(K)$. Taking limits and using continuity of $\mathscr D$ yields
\[
\mathscr D(E,K;X,\bar f)
\leq
\mathscr D(E,K;X,f^*(K)).
\]
Since $f^*(K)$ is the unique global optimizer at the reference capacity vector, $\bar f=f^*(K)$. Hence every such sequence of competing global minimizers must eventually enter the neighborhood in which the regular KKT branch is the unique stationary solution. In that neighborhood, inactive constraints at the reference point remain slack and every subset of the reference active gradients remains linearly independent, so the constraint qualification holds for any nearby minimizer. A global minimizer therefore satisfies the KKT conditions there, giving a contradiction. Therefore the differentiable branch is the unique global optimizer for every $K'$ in a sufficiently small neighborhood of $K$. In particular, the global value function is differentiable on that neighborhood.

The parametric envelope theorem then gives
\[
\frac{\partial\cR}{\partial K_e}
=
\frac{\partial\mathscr D}{\partial K_e}(E,K;X,f^*)-\xi_e^*.
\]
Only the $e$th integral in \eqref{eq:aggregateexecutioncost} depends directly on $K_e$, and Leibniz differentiation yields
\[
\frac{\partial\mathscr D}{\partial K_e}
=
\int_0^{f_e^*}p_{eK}(u,K_e;X)\,\dd u.
\]
This proves \eqref{eq:envelopeK} and \eqref{eq:capacityshadowvalue}. If $p_{eK}\leq0$, both terms in the expression for $\nu_e$ are nonnegative. If $p_{eK}=0$, the integral vanishes and $\nu_e=\xi_e^*$.

For \eqref{eq:uppercapacityproblem}, the Lagrangian is
\[
\mathcal L_K
=
\cR(E,K;X,b)
+\Lambda\left(\sum_{e\in E}w_eK_e-\bar C\right),
\qquad
\Lambda\geq0.
\]
At an interior optimum,
\[
\frac{\partial\cR}{\partial K_e}+\Lambda w_e=0,
\]
which gives \eqref{eq:capacityequalization}, together with complementary slackness \eqref{eq:resourcecomplementarity}. If the resource constraint were slack, complementary slackness would give $\Lambda=0$, and stationarity would imply $\nu_e=0$ for every active route. Therefore a positive capacity value on any active route implies $\Lambda>0$ and exhaustion of the intermediation resource. Convexity and strict convexity give the stated global sufficiency and uniqueness results.
\end{proof}

\paragraph{Proof of Theorem~\ref{thm:constructalreallocation}}
\begin{proof}
Because $x_e=w_eK_e$, the chain rule and \eqref{eq:capacityshadowvalue} give
\[
\frac{\partial\cR}{\partial x_e}
=
\frac{\partial\cR}{\partial K_e}\frac{\partial K_e}{\partial x_e}
=-\frac{\nu_e}{w_e}
=-\rho_e.
\]
Therefore every differentiable resource-preserving perturbation $g$ satisfies
\[
D_x\cR[g]
=\nabla_x\cR^{\top}g
=-\rho^{\top}g,
\]
which proves \eqref{eq:constructaldirectional}. For the infinitesimal pairwise direction $g=e_i-e_j$,
\[
D_x\cR[e_i-e_j]
=-(\rho_i-\rho_j).
\]
This derivative is negative exactly when $\rho_i>\rho_j$. Differentiability then implies that every sufficiently small feasible transfer in that direction strictly lowers $\cR$.

Consider next the constrained directional problem
\[
\max_g\ \rho^{\top}g
\qquad\text{subject to}\qquad
\mathbf 1^{\top}g=0,
\quad g^{\top}Hg\leq1.
\]
Because $H\succ0$, the feasible ellipsoid intersected with the resource-preserving hyperplane is compact and strictly convex. If the optimum is nonzero, the quadratic constraint binds. The Lagrangian first-order condition for a maximizer is
\[
\rho-\lambda\mathbf 1-\mu Hg=0,
\qquad \mu>0.
\]
Hence
\[
g=\mu^{-1}H^{-1}(\rho-\lambda\mathbf 1).
\]
Imposing $\mathbf 1^{\top}g=0$ gives the unique scalar
\[
\lambda
=\frac{\mathbf 1^{\top}H^{-1}\rho}
{\mathbf 1^{\top}H^{-1}\mathbf 1}
=\bar\rho_H.
\]
Let
\[
z_H
=H^{-1}(\rho-\bar\rho_H\mathbf 1).
\]
Then $\mathbf 1^{\top}z_H=0$ and
\[
z_H^{\top}Hz_H
=(\rho-\bar\rho_H\mathbf 1)^{\top}
H^{-1}
(\rho-\bar\rho_H\mathbf 1)
=\mathfrak G_H^2.
\]
If $\mathfrak G_H>0$, normalizing $z_H$ to satisfy $g^{\top}Hg=1$ gives exactly \eqref{eq:constructaldirection}. Its first-order execution-cost reduction is
\[
\rho^{\top}g_H^C
=(\rho-\bar\rho_H\mathbf 1)^{\top}g_H^C
=\mathfrak G_H,
\]
where the term in $\bar\rho_H$ vanishes because $\mathbf 1^{\top}g_H^C=0$. Strict convexity of the unit ellipsoid makes the maximizing direction unique. This proves \eqref{eq:constructalgain}.

The condition $\mathfrak G_H=0$ is equivalent to
\[
\rho-\bar\rho_H\mathbf 1=0,
\]
because $H^{-1}$ is positive definite. Thus $\rho_e=\Lambda$ for every active route, equivalently $\nu_e/w_e=\Lambda$. This condition does not depend on the choice of positive-definite $H$. Conversely, if the normalized capacity values are equal, every resource-preserving first-order displacement has zero directional derivative. Hence $\mathfrak G_H=0$ characterizes exhaustion of all first-order resource-preserving Constructal improvements.

If $\cR$ is convex on the resource simplex, the first-order inequality
\[
\nabla_x\cR(x)^{\top}(y-x)\geq0
\qquad\forall y\text{ with }\mathbf 1^{\top}y=\bar C
\]
is sufficient for global optimality. At an interior stationary point $\nabla_x\cR=-\Lambda\mathbf 1$, so the inner product vanishes for every resource-preserving displacement. Strict convexity gives uniqueness.

Finally, if $D_x\cR[g]<0$, differentiability implies that for sufficiently small $\varepsilon>0$,
\[
\cR(x+\varepsilon g;X,b)
<
\cR(x;X,b).
\]
At the matched execution-cost bound generated by the original allocation, Lemma~\ref{thm:duality} converts this strict cost reduction into a strict increase in cost-bounded trading capacity whenever its continuity and strict-monotonicity conditions hold. Thus the direction satisfies the Financial Constructal Hypothesis in both the cost and matched-access representations.
\end{proof}

\paragraph{Proof of Theorem~\ref{thm:constructaldynamics}}
\begin{proof}
For each $x\in\mathcal X$, the objective in \eqref{eq:metricprojectedvelocity} is strictly concave in $v$ because $H\succ0$, and the tangent cone is closed and convex. Hence $v_H(x)$ is single valued. After the linear change of coordinates induced by $H^{1/2}$, \eqref{eq:constructaldynamics} is a standard projected dynamical system on a closed convex set. Local Lipschitz continuity of $\rho$ therefore gives a unique absolutely continuous viable solution from every initial condition in $\mathcal X$ by the standard projected-dynamical-system results in \citet{DupuisNagurney1993} and \citet{NagurneyZhang1996}. Because $T_{\mathcal X}(x)$ contains only directions tangent to the affine resource constraint, every solution preserves $\mathbf 1^{\top}x=\bar C$.

The optimality condition for $v=v_H(x)$ is
\[
(Hv-\rho)^{\top}(z-v)\geq0
\qquad\forall z\in T_{\mathcal X}(x).
\]
Because the tangent set is a cone, both $z=0$ and $z=2v$ are admissible. The first choice gives
\[
(\rho-Hv)^{\top}v\geq0,
\]
and the second gives the reverse inequality. Therefore
\[
\rho^{\top}v=v^{\top}Hv.
\]
Since $\nabla_x\cR=-\rho$, the chain rule along an absolutely continuous solution gives, for almost every $t$,
\[
\frac{\dd}{\dd t}\cR(x(t))
=\nabla_x\cR(x(t))^{\top}\dot x(t)
=-\rho(x(t))^{\top}v_H(x(t))
=-v_H(x(t))^{\top}Hv_H(x(t)),
\]
which proves \eqref{eq:constructallyapunov}. Positive definiteness makes the inequality strict whenever $\dot x\neq0$.

Suppose a nonconstant periodic orbit with period $T>0$ existed. Integrating \eqref{eq:constructallyapunov} over one period would give
\[
0
=\cR(x(T))-\cR(x(0))
=-\int_0^T\dot x(t)^{\top}H\dot x(t)\,\dd t.
\]
The integral can vanish only if $\dot x(t)=0$ almost everywhere, contradicting nonconstancy. Hence no nonconstant periodic capacity orbit exists within a fixed route set.

At an interior point of the resource simplex, the only first-order restriction is $\mathbf 1^{\top}v=0$. Solving the unconstrained quadratic first-order condition subject to that equality gives
\[
v_H
=H^{-1}(\rho-\bar\rho_H\mathbf 1).
\]
Substitution yields
\[
v_H^{\top}Hv_H
=(\rho-\bar\rho_H\mathbf 1)^{\top}
H^{-1}
(\rho-\bar\rho_H\mathbf 1)
=\mathfrak G_H^2,
\]
which proves \eqref{eq:interiormetricdynamic}.

A point $x^*$ is stationary if and only if $v_H(x^*)=0$. Setting $v=0$ in the variational optimality condition for \eqref{eq:metricprojectedvelocity} shows that this is equivalent to
\[
\rho(x^*)^{\top}z\leq0
\qquad\forall z\in T_{\mathcal X}(x^*).
\]
For a convex set, $y-x^*\in T_{\mathcal X}(x^*)$ for every $y\in\mathcal X$, and the condition is therefore equivalent to \eqref{eq:constructalVI}. It contains no $H$, so the stationary set is metric invariant. Since $\nabla\cR=-\rho$, \eqref{eq:constructalVI} is the first-order variational inequality for minimizing $\cR$ over $\mathcal X$. Convexity makes it sufficient for global minimization and strict convexity makes the minimizer unique.
\end{proof}

\paragraph{Proof of Corollary~\ref{thm:capacitycomparative}}
\begin{proof}
Because $\psi_{eK}<0$, any feasible capacity vector with slack intermediation resources can be improved by increasing at least one $K_e$. The resource constraint therefore binds. Strict convexity in $K$ follows from $\psi_{eKK}>0$, so the constrained minimizer is unique. The first-order conditions are
\[
\psi_{eK}(q_e,K_e^*)+\Lambda w_e=0,
\]
which give \eqref{eq:marginalrelief}.

Define
\[
h_e=\psi_{eKK}(q_e,K_e^*)>0,
\qquad
g_i=-\psi_{iqK}(q_i,K_i^*)>0.
\]
The bordered Jacobian of the first-order system is
\[
J=
\begin{pmatrix}
H&w\\
w^{\top}&0
\end{pmatrix},
\qquad
H=\operatorname{diag}(h_1,\ldots,h_m).
\]
If $J(x,a)^{\top}=0$, then $x=-aH^{-1}w$ and
\[
0=w^{\top}x=-a\,w^{\top}H^{-1}w.
\]
Since $H$ is positive definite and $w\neq0$, $a=0$ and then $x=0$. Hence $J$ is nonsingular and the implicit-function theorem applies.

Differentiating with respect to $q_i$ gives
\begin{align*}
h_iK_{i,q_i}^*-g_i+w_i\Lambda_{q_i}&=0,\\
h_jK_{j,q_i}^*+w_j\Lambda_{q_i}&=0\quad(j\neq i),\\
\sum_{j=1}^mw_jK_{j,q_i}^*&=0.
\end{align*}
Solving yields
\[
\Lambda_{q_i}
=
\frac{w_i g_i/h_i}{\sum_{j=1}^m w_j^2/h_j}>0,
\]
\[
K_{j,q_i}^*
=-\frac{w_j}{h_j}\Lambda_{q_i}<0
\quad(j\neq i),
\]
and
\[
K_{i,q_i}^*
=
\frac{g_i}{h_i}
\frac{\sum_{j\neq i}w_j^2/h_j}{\sum_{j=1}^m w_j^2/h_j}>0.
\]
\end{proof}

\paragraph{Proof of Theorem~\ref{thm:selectionliquidity}}
\begin{proof}
For each structure $s$, the capacity-optimized value is a nested value function. At a regular interior optimizer $K_s^*(q)$, the envelope theorem gives
\[
M_s(q)
=
\frac{\dd\mathcal V_s(q)}{\dd q}
=
\frac{\partial}{\partial q}
\cR_s\!\left(K_s^*(q);X,q\hat b\right),
\]
because the derivative through $K_s^*(q)$ vanishes by the first-order conditions for the capacity problem. Thus $M_s(q)$ is the marginal increase in minimum execution cost generated by scaling the same trading pattern after capacity has already been optimally reallocated within structure $s$.

By definition,
\[
\Delta'(q)
=
\mathcal V_0'(q)-\mathcal V_1'(q)
=M_0(q)-M_1(q).
\]
Condition~\eqref{eq:marginaladvantage} therefore implies $\Delta'(q)>0$ on $I$. Hence $\Delta$ is strictly increasing and one-to-one. Because the three levels $0$, $\Delta_G-\chi_{10}$, and $\Delta_G+\chi_{01}$ lie in $\Delta(I)$, the intermediate-value theorem and strict monotonicity give unique solutions $q_A$, $q_{10}$, and $q_{01}$ to \eqref{eq:generalaccessboundary}--\eqref{eq:generalforwardboundary}. Since
\[
\Delta_G-\chi_{10}
<
\Delta_G+\chi_{01},
\]
strict monotonicity gives $q_{10}<q_{01}$.

Now compare decision-interval costs. If the inherited structure is $0$, retaining it costs
\[
G_0+\mathcal V_0(q),
\]
whereas switching to $1$ costs
\[
G_1+\mathcal V_1(q)+\chi_{01}.
\]
Switching is strictly cheaper exactly when
\[
\Delta(q)>\Delta_G+\chi_{01}.
\]
Since $\Delta$ is strictly increasing, this occurs exactly for $q>q_{01}$. If the inherited structure is $1$, switching to $0$ is strictly cheaper exactly when
\[
G_0+\mathcal V_0(q)+\chi_{10}
<
G_1+\mathcal V_1(q),
\]
or equivalently
\[
\Delta(q)<\Delta_G-\chi_{10},
\]
which occurs exactly for $q<q_{10}$. With inherited structure retained at equality, neither direction switches for $q\in[q_{10},q_{01}]$. The interval is therefore a genuine region of history dependence rather than merely a set of cost indifference points.

For the Financial Constructal comparison, a switch $0\to1$ lowers minimum execution cost exactly when
\[
\mathcal V_1(q)\leq\mathcal V_0(q),
\]
which is equivalent to $\Delta(q)\geq0$ and, by strict monotonicity, to $q\geq q_A$. The forward switching boundary lies weakly on that side of $q_A$ exactly when
\[
q_{01}\geq q_A
\quad\Longleftrightarrow\quad
\Delta(q_{01})\geq\Delta(q_A)
\quad\Longleftrightarrow\quad
\Delta_G+\chi_{01}\geq0.
\]
Likewise, a switch $1\to0$ lowers minimum execution cost exactly when $\Delta(q)\leq0$, equivalently $q\leq q_A$. The reverse switching boundary lies weakly on that side exactly when
\[
q_{10}\leq q_A
\quad\Longleftrightarrow\quad
\Delta_G-\chi_{10}\leq0.
\]
These equivalences establish \eqref{eq:generalforwardconstructal} and \eqref{eq:generalreverseconstructal}.

The divergence regions now follow from the same ordering. If $\Delta_G+\chi_{01}<0$, then
\[
\Delta(q_{01})<\Delta(q_A),
\]
so $q_{01}<q_A$. For every $q\in(q_{01},q_A)$, total intermediation cost selects structure $1$ while $\Delta(q)<0$, meaning $\mathcal V_1(q)>\mathcal V_0(q)$. The selected change therefore raises minimum execution cost. If $\Delta_G-\chi_{10}>0$, then $q_{10}>q_A$; for every $q\in(q_A,q_{10})$, a reverse switch selected while demand is falling moves from structure $1$ to structure $0$ even though $\Delta(q)>0$, so the reverse change raises minimum execution cost.

Finally differentiate the boundary equations. From
\[
\Delta(q_{01})=\Delta_G+\chi_{01}
\]
and $\Delta'(q_{01})=M_0(q_{01})-M_1(q_{01})>0$, the implicit-function theorem gives
\[
\frac{\partial q_{01}}{\partial\chi_{01}}
=
\frac{1}{M_0(q_{01})-M_1(q_{01})},
\qquad
\frac{\partial q_{01}}{\partial\Delta_G}
=
\frac{1}{M_0(q_{01})-M_1(q_{01})}.
\]
Similarly, differentiating
\[
\Delta(q_{10})=\Delta_G-\chi_{10}
\]
gives
\[
\frac{\partial q_{10}}{\partial\chi_{10}}
=-\frac{1}{M_0(q_{10})-M_1(q_{10})},
\qquad
\frac{\partial q_{10}}{\partial\Delta_G}
=
\frac{1}{M_0(q_{10})-M_1(q_{10})}.
\]
The first switching-cost derivative moves the upper boundary outward and the second moves the lower boundary outward, so $q_{01}-q_{10}$ increases strictly with either adjustment cost. The denominator in each derivative is the marginal execution-cost difference between the two capacity-optimized structures, which proves the final statement.
\end{proof}

\paragraph{Proof of Theorem~\ref{thm:hierarchy}}
\begin{proof}
For $q>0$,
\[
\Delta_J'(q)
=q^{\delta-1}
\left(\alpha\gamma q^{\gamma-\delta}-\beta\delta\right).
\]
The bracketed term is strictly increasing from $-\beta\delta$ to infinity, so $\Delta_J'$ has a unique zero at $q_m$. Hence $\Delta_J$ decreases on $(0,q_m)$ and increases on $(q_m,\infty)$. Since $\Delta_J(0)=-F<0$ and $\Delta_J(q)\to\infty$, there is exactly one positive root $q^*>q_m$.

The execution-cost difference factors as
\[
\Delta_V(q)
=q^{\delta}\left(\alpha q^{\gamma-\delta}-\beta\right),
\]
so its unique positive root is $q_A$. Since $\delta/\gamma<1$,
\[
q_m
=q_A\left(\frac{\delta}{\gamma}\right)^{1/(\gamma-\delta)}
<q_A.
\]
At $q_A$, $\Delta_V(q_A)=0$ and therefore $\Delta_J(q_A)=-F<0$. Because $q_A>q_m$ and $\Delta_J$ is strictly increasing on $(q_m,\infty)$, its unique zero satisfies $q^*>q_A$. This proves the ordering and the two structural rankings.

For the first three comparative statics, apply the implicit-function theorem to
\[
\Psi(q,F,\alpha,\beta)
=-F+\alpha q^{\gamma}-\beta q^{\delta}.
\]
At $q^*$, $\Psi_q=\Delta_J'(q^*)>0$, which gives
\[
\frac{\partial q^*}{\partial F}
=\frac{1}{\Delta_J'(q^*)}>0,
\]
\[
\frac{\partial q^*}{\partial \alpha}
=-\frac{(q^*)^{\gamma}}{\Delta_J'(q^*)}<0,
\qquad
\frac{\partial q^*}{\partial \beta}
=\frac{(q^*)^{\delta}}{\Delta_J'(q^*)}>0.
\]
For the resource comparative static, write
\[
\Delta_J(q)
=-F+\bar C^{-\eta}
\left(a_Dn^{\eta+1}q^{\gamma}-a_Hn^{\delta}q^{\delta}\right).
\]
At $q^*$ the bracketed term equals $F\bar C^{\eta}$, so
\[
\frac{\partial\Delta_J}{\partial\bar C}(q^*)
=-\frac{\eta F}{\bar C}.
\]
Implicit differentiation therefore yields \eqref{eq:qstarresource}.

Finally, substituting the primitive coefficients $\alpha=a_Dn^{\eta+1}\bar C^{-\eta}$ and $\beta=a_Hn^{\delta}\bar C^{-\eta}$ into $q_A=(\beta/\alpha)^{1/(\gamma-\delta)}$ gives \eqref{eq:qAmarketscale}. Log differentiation with respect to $n$ yields the stated elasticity and its three sign cases.
\end{proof}

\paragraph{Proof of Corollary~\ref{thm:hysteresis}}
\begin{proof}
On the branch $q>q_m$, Theorem~\ref{thm:hierarchy} gives $\Delta_V'(q)=\Delta_J'(q)>0$, so the marginal single-crossing condition of Theorem~\ref{thm:selectionliquidity} holds with structure $0=D$, structure $1=H$, and $\Delta_G=F$. Continuity and strict monotonicity of $\Delta_J$ on this branch, together with \eqref{eq:hystcostcondition}, give a unique $q_{HD}\in(q_m,q^*)$ satisfying $\Delta_J(q_{HD})=-\chi_{HD}$ and a unique $q_{DH}>q^*$ satisfying $\Delta_J(q_{DH})=\chi_{DH}$. The added assumption $q_{DH}<\bar q$ keeps both switching boundaries inside the common hard-capacity domain. The transition rule then retains either inherited market structure throughout $[q_{HD},q_{DH}]$.

At each threshold $\Delta_J'(q)>0$. The implicit-function theorem gives
\[
\frac{\partial q_{DH}}{\partial\chi_{DH}}
=\frac{1}{\Delta_J'(q_{DH})}>0,
\qquad
\frac{\partial q_{HD}}{\partial\chi_{HD}}
=-\frac{1}{\Delta_J'(q_{HD})}<0,
\]
so the hysteresis width increases with either switching cost.

A realized switch $D\to H$ lowers minimum execution cost exactly when
\[
\Delta_V(q)=\mathcal V_D(q)-\mathcal V_H(q)\geq0,
\]
which by Theorem~\ref{thm:hierarchy} is equivalent to $q\geq q_A$. Likewise, a realized switch $H\to D$ is execution-cost improving exactly when $\Delta_V(q)\leq0$, which is equivalent to $q\leq q_A$. These conditions apply whether the state moves continuously or jumps.

Under continuous upward crossing, the switch occurs at $q_{DH}>q^*>q_A$ and is therefore execution-cost improving. Under continuous downward crossing, the switch occurs at $q_{HD}$ and is execution-cost improving if and only if $q_{HD}\leq q_A$. Both points lie on the increasing branch of $\Delta_J$, so
\[
q_{HD}\leq q_A
\quad\Longleftrightarrow\quad
\Delta_J(q_{HD})\leq\Delta_J(q_A).
\]
Using $\Delta_J(q_{HD})=-\chi_{HD}$ and $\Delta_J(q_A)=-F$ gives \eqref{eq:reverseconstructalcondition}.
\end{proof}

\paragraph{Proof of Theorem~\ref{thm:treasuryrecovery}}
\begin{proof}
For the active alternative-intermediary problem define
\[
\widetilde\Pi_N(K,m)=R_N(K,m)-c_N(K).
\]
Its second derivative is
\[
\widetilde\Pi_{NKK}=R_{NKK}-c_N''<0,
\]
so the active objective is strictly concave. The maintained interiority condition makes \eqref{eq:alternativeFOC} necessary and sufficient and the active optimizer unique.

Let
\[
G(K,m)=R_{NK}(K,m)-c_N'(K).
\]
At the active optimum,
\[
G_K=R_{NKK}-c_N''<0.
\]
The implicit-function theorem therefore gives
\[
\frac{\dd\widehat K_N}{\dd m}
=-\frac{G_m}{G_K}
=
\frac{R_{NKm}}{c_N''-R_{NKK}}>0,
\]
which is \eqref{eq:alternativecapacityresponse}. Composing with $m=m_D(\theta)$ and using \eqref{eq:dealercompensationresponse} gives \eqref{eq:alternativecapacitytheta}.

The envelope theorem applied to \eqref{eq:operatingsurplus} gives
\[
W_N'(m)=R_{Nm}(\widehat K_N(m),m)>0,
\]
so $W_N$ is continuous and strictly increasing. Condition \eqref{eq:entrycrossing} and the intermediate-value theorem give a unique $m_E$ with $W_N(m_E)=F_N$. Since $m_D'(\theta)>0$, the map $\theta\mapsto m_D(\theta)$ is strictly increasing and therefore crosses $m_E$ at a unique $\theta_E\in(\theta_L,\theta_H)$. The global problem \eqref{eq:alternativeProfit} compares the inactive payoff zero with active operating surplus net of $F_N$. Hence inactivity is optimal below $\theta_E$ and activity is optimal above it, with both choices optimal at equality. Because $F_N>0$ and the active solution is interior, entry occurs with strictly positive capacity and changes the active route set.

Under the independent-channel condition, aggregate supportable turnover is the sum of the two route capacities in turnover units as stated in \eqref{eq:treasuryturnovercapacity}. Differentiating and applying the chain rule gives
\[
\frac{\dd T^*}{\dd\theta}
=
\tau_{D,K}\bar K_D'(\theta)
+
\tau_{N,K}
\frac{\dd\widehat K_N}{\dd m}
 m_D'(\theta),
\]
and substitution of \eqref{eq:alternativecapacityresponse} yields \eqref{eq:turnoverrecoveryderivative}. Since $\tau_{D,K}>0$, $\bar K_D'<0$, and the alternative term is positive, aggregate supportable turnover is weakly nondecreasing in the tightening index exactly when \eqref{eq:marginalrecoverycondition} holds. This proves necessity and sufficiency of the marginal recovery condition. Under \eqref{eq:linearturnoverrequirement}, inverse differentiation gives $\tau_{m,K}=1/\kappa_m$, producing the linear special case.

For the Financial Constructal comparison let $A^{(1)}$ denote the incumbent-only structure and $A^{(2)}$ the post-entry structure at the same $\theta$, $X$, and trading requirement $b$. Under the maintained nesting conditions, every incumbent route and capacity remains available and the shared constraint set is not tightened. Any flow feasible under $A^{(1)}$ is therefore feasible under $A^{(2)}$ after assigning zero flow to the new route. Hence
\[
\mathcal F(A^{(1)};X,b)
\subseteq
\mathcal F(A^{(2)};X,b).
\]
Minimization over the larger feasible set gives
\[
\cR(A^{(2)};X,b)
\leq
\cR(A^{(1)};X,b).
\]
If entry instead consumes shared resources, reduces incumbent capacity, or tightens a coupled constraint, this set inclusion need not hold and no Constructal ordering follows from entry alone.
\end{proof}

\begin{lemma}[Existence and uniqueness of minimum-cost execution]
\label{lem:flowexistence}
For fixed $(E,K,X,b)$, suppose the feasible-flow set
\begin{equation}
\mathcal F(E,K,b)
=\left\{f\ \middle|\ B_Ef=b_E,\ f\geq0,\ d_e(f_e;X)\leq K_e\ \forall e\right\}
\label{eq:flowsetappendix}
\end{equation}
is nonempty and $f\mapsto\mathscr D(E,K;X,f)$ is continuous. Then the minimum in \eqref{eq:effectiveR} is attained. If $\mathscr D$ is strictly convex on $\mathcal F(E,K,b)$, the cost-minimizing routing allocation is unique.
\end{lemma}

\begin{proof}
The set $\mathcal F(E,K,b)$ is closed because it is the intersection of an affine subspace with closed coordinate inequalities. It is bounded because each $d_e$ is strictly increasing and unbounded, so $d_e(f_e;X)\leq K_e$ implies $0\leq f_e\leq d_e^{-1}(K_e;X)$. Hence the set is compact. Continuity of $\mathscr D$ and the Weierstrass theorem imply attainment.

The feasible set is also convex. For each channel, strict monotonicity of $d_e$ makes the sublevel restriction $d_e(f_e;X)\leq K_e$ equivalent to the interval restriction $0\leq f_e\leq d_e^{-1}(K_e;X)$. Intersecting these intervals with the affine conservation equations preserves convexity. If two distinct minimizers $f^1$ and $f^2$ existed, every convex combination $f^\alpha=\alpha f^1+(1-\alpha)f^2$ with $\alpha\in(0,1)$ would remain feasible. Strict convexity would imply
\[
\mathscr D(E,K;X,f^\alpha)
<
\alpha\mathscr D(E,K;X,f^1)
+(1-\alpha)\mathscr D(E,K;X,f^2),
\]
contradicting optimality. The minimizer is therefore unique.
\end{proof}

\end{document}